# Generalized coherent states with matrix arguments and applications in quantum information

**Dušan POPOV**

[a] University Politehnica Timisoara, Department of Physical Foundations of Engineering, B-dul Vasile Pârvan No. 2, 300223 Timisoara, Romania
[b] Serbian Academy of Nonlinear Sciences (SANS), Kneza Mihaila 36, Beograd-Stari Grad, Belgrade, Serbia
E-mail: dusan_popov@yahoo.co.uk
ORCID: https://orcid.org/0000-0003-3631-3247

**Abstract**

In this work, we construct a new type of truncated generalized coherent states that take a $d \times d$ square matrix as argument which is a linear combination of Fock projectors, with the coefficients being independent complex variables. These coherent states satisfy all general requirements imposed on standard coherent states and exhibit sub-Poissonian statistics. We have analyzed, in parallel, the properties of both pure and mixed (thermal) states. As applications, we examine a system of non-interacting bosons, as well as the role that truncated generalized coherent states can play in the construction of multi-qubit systems within the context of quantum information.

**Key words:** coherent states; singular matrix; ladder operators; density operator; quantum computing.

## 1. Introduction

In the study of physical phenomena, the concept of matrix is often invoked because these describe physical reality in a more intuitive form. The problem of the eigenvectors and eigenvalues of a quantum system’s Hamiltonian is perhaps the most readily accessible example of the use of matrices in quantum mechanics. Alongside infinite matrices, those of finite dimensions and, among them, square matrices, occupy a privileged position. A square matrix in which all elements outside the main diagonal are equal to zero is called a diagonal matrix. The word "special" here refers to the fact that the main diagonal of these square matrices contains only a single element, equal to 1, the rest of the elements being equal to zero (see, e.g. [1], [2], [3] and the references therein).

Let us highlight a few matrix properties that will be useful in the sections that follow.

In quantum mechanics and quantum field theory, a special Hilbert space, called Fock space, is used. The elements of this space are known as Fock vectors, which, in the Dirac formalism, are denoted by the ket $|k>$, where $k = 0,1,...,k_{\max} \leq \infty$ represents the number of particles occupying the respective quantum state. Fock vectors ket $|k>$ are represented by column matrices of dimensions $d \times 1$, which have a single element equal to 1, with all the others being zero. Their transpose (or dual) vectors, bra $<k|$, can be written as the row matrix, of dimension $1 \times d$, with the same structure. Their inner (or scalar) product is $<j|k> = \delta_{jk}$, which mens that the Fock vectors are orthogonal.

Let us consider a vector space of dimension $d < \infty$, spanned by column special matrices (vectors) $|k>$, as well as their dual space spanned by the row special adjoins matrices (vectors) $<k|$, $k = 0,1,2,...,d-1$. In these matrix vectors, only the $(k+1)$-th element is equal to 1, while the remaining elements are equal to zero. Obviously, the vacuum state is given by a column vector that has all elements equal to zero, except for the first one, which is equal to 1 and it is denoted by $|0>$. The matrices (vectors) in the two spaces are linearly independent. Consequently, these matrices (vectors) form a basis (Fock-basis), so that any column or row matrix (vector) can be expressed as a linear combination of these vectors.

$$|v> = \sum_{k=0}^{d-1} a_k |k> \quad , \quad <w| = \sum_{m=0}^{d-1} b_m <m| \; , \quad <w|v> = \sum_{k=0}^{d-1} b_k \, a_k \tag{1.1}$$

Although the $|n>$ vectors (column matrices) are orthogonal and constitute a basis, they do not satisfy the idempotence property, i.e. $\left(|k>\right)^m \neq |k>$, because the matrices are not square.

In general, the product of a ket vector $|n>$ and a bra vector $<k|$ is called an outer product and is represented as a $(d_n \times 1)(1 \times d_k) = (d_n \times d_k)$ matrix. But, when dealing with Fock vectors from a $d$-dimensional space, the product matrix is square, of dimensions $d \times d$, only if the two vectors are mutually conjugate.

$$|n><k| = \delta_{n\,k} = \begin{cases} \quad\quad 0, & k \neq n \\ |k><k| \equiv \mathcal{u}_k \, , & k = n \end{cases} \tag{1.2}$$

The idempotence property is satisfied, instead, by the projectors of these matrices, that is, by the special singular matrices, of dimensions $d \times d$, i.e. by $\mathcal{u}_k \equiv |k><k|$. In short, the projector $|k><k|$ represents a special square singular diagonal matrix, which can be written as follows:

$$\mathcal{u}_k = \mathcal{M}_{[d \times d]} \equiv \left[ \delta_{k+1,k+1} \right] \Big|_{k=0,1,...,d-1} \tag{1.3}$$

The special diagonal square matrices $\mathcal{u}_k$ also form a $d$ - dimensional truncated Hilbert vector subspace $\mathcal{H}_d$ of diagonal matrices of rank $d \times d$. These matrices satisfy the properties of orthogonality and idempotence

$$\mathcal{u}_k \cdot \mathcal{u}_m = \mathcal{u}_k \, \delta_{k\,m} \quad , \quad \left(\mathcal{u}_k\right)^m = \left(|k><k|\right)^m = \mathcal{u}_k \tag{1.4}$$

Consequently, any diagonal square complex matrix $\mathcal{Z}$ with the elements $z_{k\,k} = z_k$, $k = 0,1,2,...,d-1$ can be decomposed into a basis of special diagonal square matrices

$$\mathcal{Z} \equiv \mathcal{M}_{[d \times d]}\left(z_{kk}\right) = \sum_{k=0}^{d-1} z_k \, \mathcal{u}_k \tag{1.5}$$

or, explicitly

$$\mathcal{Z} = \begin{pmatrix} z_0 & 0 & \ddots & 0 \\ 0 & z_1 & \ddots & \ddots \\ \ddots & \ddots & \ddots & 0 \\ 0 & 0 & \ddots & z_{d-1} \end{pmatrix} = z_0 \begin{pmatrix} 1 & 0 & \ddots & 0 \\ 0 & 0 & \ddots & \ddots \\ \ddots & \ddots & \ddots & 0 \\ 0 & 0 & \ddots & 0 \end{pmatrix} + ... + z_{d-1} \begin{pmatrix} 0 & 0 & \ddots & 0 \\ 0 & 0 & \ddots & \ddots \\ \ddots & \ddots & \ddots & 0 \\ 0 & 0 & \ddots & 1 \end{pmatrix} \tag{1.6}$$

Then, the integer power of the complete (matrix) number $\mathcal{Z}^m$ is:

$$\mathcal{Z}^m = \left( \sum_{k=0}^{d-1} z_k \, \mathcal{u}_k \right)^m = z_0^m \, \mathcal{u}_0 + z_1^m \, \mathcal{u}_1 + ... + z_{d-1}^m \, \mathcal{u}_{d-1} = \sum_{k=0}^{d-1} \left(z_k\right)^m \mathcal{u}_k \tag{1.7}$$

The above $d \times d$ matrices are in fact the $d \times d$ projectors $\mathcal{u}_k$ acting on a $d$-dimensional Hilbert subspace $\mathcal{H}_d$. Alternatively, the Fock vectors $|n>$ belong to the infinite-dimensional Hilbert space known as Fock space $\mathcal{H}_F$. The total space is constituted by the elements obtained as the tensor product of the two spaces: $\mathcal{H}_{total} = \mathcal{H}_d \otimes \mathcal{H}_F$. For example, $\mathcal{u}_k \otimes |n>$ will be a matrix of dimension $d^2 \times d$, in which all elements will be equal to zero, with the exception of the element resulting from the (usual) multiplication of the element at position $(k+1, k+1)$ by the element at position $(n+1, 1)$, both of which are equal to 1, the result of which will be 1.

On the other hand, the multiplication of the projector $\mathcal{u}_k = |k><k|$ onto a Fock subspace $|n>$ (and named the Fock projectors), performed in the same way as standard matrix multiplication, results in a Fock vector whose index is equal to the index of the projector, $|k>$:

$$\mathcal{u}_k \, |n> = |k><k|n> = |k> \delta_{kn} = |k> \tag{1.8}$$

Now, let us consider an analytical function $f(\mathcal{x})$ with truncated their Taylor series

$$f(\mathcal{x}) = \sum_{n=0}^{d-1} c_n \, \mathcal{x}^n \tag{1.9}$$

For the case $\mathcal{x} = \mathcal{Z}$ the expansion will be

$$\begin{aligned} f(\mathcal{Z}) = f\left( \sum_{k=0}^{d-1} z_k \, \mathcal{u}_k \right) = c_0 \, I_d + \sum_{n=1}^{d-1} c_n \left( \sum_{k=0}^{d-1} z_k \, \mathcal{u}_k \right)^n = c_0 \sum_{k=0}^{d-1} \mathcal{u}_k + \sum_{n=1}^{d-1} c_n \sum_{k=0}^{d-1} z_k^n \, \mathcal{u}_k = \\ = \sum_{k=0}^{d-1} \left( c_0 + \sum_{n=1}^{\infty} c_n z_k^n \right) \mathcal{u}_k = \sum_{k=0}^{d-1} f(z_k) \mathcal{u}_k \end{aligned} \tag{1.10}$$

Therefore, the following fundamental relation, as result of the properties of Fock projectors are valid

$$f\left( \sum_{k=0}^{d-1} z_k \, \mathcal{u}_k \right) = \sum_{k=0}^{d-1} f(z_k) \mathcal{u}_k \tag{1.11}$$

If all variables $z_k$ are zero, or $\mathcal{Z} = 0$, the function will be

$$f(\mathcal{Z} = 0) = \sum_{k=0}^{d-1} f(0) \mathcal{u}_k = f(0) \sum_{k=0}^{d-1} \mathcal{u}_k = f(0) I_d \tag{1.12}$$

For particular case where a function $g$ depends on only a single variable, say $z$, for the above relation to be valid, an additional condition is imposed. The expansion will be

$$
\begin{aligned}
g\left(z \mathcal{U}_k\right) = c_0 \left(z \mathcal{U}_k\right)^0 + \sum_{n=1}^{\infty} c_n z^n \mathcal{U}_k = c_0 I_d + \left(\sum_{n=1}^{d-1} c_n z_k^n\right) \mathcal{U}_k = \\
= g(0) I_d + \left[g(z) - g(0)\right] \mathcal{U}_k
\end{aligned} \tag{1.13}
$$

so that finally, we obtain

$$
g\left(z \mathcal{U}_k\right) = g(z) \mathcal{U}_k + g(0)\left(I_d - 1\right) \mathcal{U}_k \tag{1.14}
$$

It follows from this that $g\left(z \mathcal{U}_k\right) = g(z) \mathcal{U}_k$ only if $g(0) = 0$.

The generalized relations are also valid:

$$
f\left(\mathcal{Z}^s\right) = f\left(\sum_{k=0}^{d-1} \left(z_k\right)^s \mathcal{U}_k\right) = \sum_{k=0}^{d-1} f\left(z_k^s\right) \mathcal{U}_k \tag{1.15}
$$

The above result means that any function depending on the diagonal square matrix variable $\mathcal{Z}$ can be written in matrix form as follows:

$$
f(\mathcal{Z}) = \sum_{k=0}^{d-1} f\left(z_k\right) \mathcal{U}_k = \begin{pmatrix} f(z_0) & 0 & \ddots & 0 \\ 0 & f(z_1) & \ddots & \ddots \\ \ddots & \ddots & \ddots & 0 \\ 0 & 0 & \ddots & f(z_{d-1}) \end{pmatrix} \tag{1.16}
$$

Formally, the matrix variable $\mathcal{Z}$ can also be viewed as a vector: $\mathcal{Z} = |\mathcal{Z}| e^{\mathrm{i}\varphi_Z}$, so that we can write its magnitude as

$$
|\mathcal{Z}| = \sqrt{\mathcal{Z}\mathcal{Z}^*} = \sqrt{\left(\sum_{k=0}^{d-1} z_k \mathcal{U}_k\right)\left(\sum_{m=0}^{d-1} z_k^* \mathcal{U}_m\right)} = \sqrt{\sum_{k=0}^{d-1} |z_k|^2 \mathcal{U}_k} \tag{1.17}
$$

On the other hand,

$$
\mathcal{Z} = |\mathcal{Z}|\left(\cos\varphi_Z + \mathrm{i} \sin\varphi_Z\right) \; , \quad \mathcal{Z} = \sum_{k=0}^{d-1} z_k \mathcal{U}_k = \sum_{k=0}^{d-1} |z_k| \left(\cos\varphi_{z_k} + \mathrm{i} \sin\varphi_{z_k}\right) \mathcal{U}_k \tag{1.18}
$$

$$
|\mathcal{Z}| \cos\varphi_Z = \sum_{k=0}^{d-1} |z_k| \cos\varphi_{z_k} \mathcal{U}_k \quad , \quad |\mathcal{Z}| \sin\varphi_Z = \sum_{k=0}^{d-1} |z_k| \sin\varphi_{z_k} \mathcal{U}_k \tag{1.19}
$$

$$
\varphi_Z = \arctan\left(\frac{\sum_{k=0}^{d-1} |z_k| \sin\varphi_{z_k} \mathcal{U}_k}{\sum_{k=0}^{d-1} |z_k| \cos\varphi_{z_k} \mathcal{U}_k}\right) \tag{1.20}
$$

In the matrix manner, the variable $\mathcal{Z}$ can be written as

$$
\mathcal{Z} = |\mathcal{Z}| e^{\mathrm{i}\varphi_Z} = \sum_{k=0}^{d-1} |z_k| e^{\mathrm{i}\varphi_k} \mathcal{U}_k = \begin{pmatrix} |z_0| e^{\mathrm{i}\varphi_0} & 0 & \ddots & 0 \\ 0 & |z_1| e^{\mathrm{i}\varphi_1} & \ddots & \ddots \\ \ddots & \ddots & \ddots & 0 \\ 0 & 0 & \ddots & |z_{d-1}| e^{\mathrm{i}\varphi_{d-1}} \end{pmatrix} \tag{1.21}
$$

As will be seen from what follows, coherent states and their complex conjugate counterparts are represented as column and row matrices, respectively, while their corresponding projectors are diagonal square matrices. This highlights the value of a deeper study into the connection between column, row and diagonal matrices and, by extension, coherent states (particularly those with a matrix argument), within the mathematical framework of quantum mechanics.

Finally, let us note that the generalized formula, in which the function is analytic and which is based on the properties of the Fock projector $\mathcal{u}_k$, is

$$f\left(|\mathcal{Z}|^s\right) = f\left(\sum_{k=0}^{d-1}\left(|z_k|\right)^s \mathcal{u}_k\right) = \sum_{k=0}^{d-1} f\left(|z_k|^s\right)\mathcal{u}_k \tag{1.22}$$

This relation will be very useful for the demonstrations that follow.

The purpose of this paper is to highlight the properties of truncated generalized coherent states for which the argument is not a simple complex variable, but it is instead replaced by a $d \times d$ diagonal matrix. This matrix is a linear combination of a set of complex variables $z_k$ and the Fock projectors $\mathcal{u}_k$, a combination whose coefficients are actually the complex variables $z_k$.

The paper is organized as follows: In Sec. 2, we introduce a pair of ladder operators that obey the properties of normal operator ordering (DOOT). In Sec. 3, we define generalized truncated coherent states generated by these newly introduced operators and verify the properties they satisfy, specifically their non-classicality properties by calculating their corresponding generalized Mandel parameter (in Sec. 4). Sec. 5 is dedicated to examining mixed (thermal) states constructed using the concepts from the preceding sections. In Sec. 6, we apply the previous results to the study of the properties of identical particles (bosons) systems. Sec. 7 addresses a new application of these coherent states: their use in the field of quantum information. Sec. 8 presents several observations and conclusions regarding the role and applications of the previously defined generalized truncated coherent states.

## 2. Nonlinear operators and DOOT technique

The generalized CSs are generated by a pair of ladder operators: the creation $\hat{\mathcal{A}}_+ = {}_p f_q\left(\hat{\mathcal{N}}\right)\hat{a}^+$ and the annihilation $\hat{\mathcal{A}}_- = \hat{a}\,{}_p f_q\left(\hat{\mathcal{N}}\right)$. These operators are connected with the canonical operators $\hat{a}^+$ and $\hat{a}$ through a nonlinearity or deformation function ${}_p f_q\left(\hat{\mathcal{N}}\right) = f\left(\hat{a}^+\hat{a}\right)$ which depend of the particle number operator $\hat{\mathcal{N}} = \hat{a}^+\hat{a}$. The nonlinearity function ${}_p f_q\left(\hat{\mathcal{N}}\right)$ can be arbitrary, up to a point, as long as it ensures that the normalization function is an analytic function (non-analytic ones having no physical meaning). Moreover, the nonlinearity function ${}_p f_q\left(\hat{\mathcal{N}}\right)$ is an operator-valued function which satisfy the following general relation

$${}_p f_q\left(\hat{\mathcal{N}} + m\right)|n+p> = f\left(n+p+m\right)|n+p> \tag{2.1}$$

In this paper we choose the nonlinearity function in the following manner

$$_{p}f_{q}\left(\hat{\mathcal{N}}\right)=\sqrt{\frac{\prod_{j=1}^{q}\left(b_j-1+\hat{\mathcal{N}}\right)}{\prod_{i=1}^{p}\left(a_i-1+\hat{\mathcal{N}}\right)}}\ ,\qquad {}_{p}f_{q}\left(\hat{\mathcal{N}}\right)|n>=\sqrt{\frac{\prod_{j=1}^{q}\left(b_j-1+n\right)}{\prod_{i=1}^{p}\left(a_i-1+n\right)}}\,|n> \tag{2.2}$$

Although the nonlinear creation / annihilation operators depend on the integers $p$ and $q$, but, to simplify writing the formulas, we will not explicitly write this dependence, so we will not write ${}_{p}\hat{\mathcal{A}}_{q,+}$ and ${}_{p}\hat{\mathcal{A}}_{q,-}$, but only $\hat{\mathcal{A}}_{+}$ and $\hat{\mathcal{A}}_{-}$. The actions of these operators and their adjoins on the Fock vectors $\left\{|n>,\ n=0,1,...,d-1\right\}$ are

$$\begin{aligned}
&\hat{\mathcal{A}}_{-}|n>=\sqrt{{}_{p}e_{q}(n)}\,|n-1>\ ,\quad <n|\hat{\mathcal{A}}_{+}=\sqrt{{}_{p}e_{q}(n)}<n-1|\ ,\\
&\hat{\mathcal{A}}_{+}|n>=\sqrt{{}_{p}e_{q}(n+1)}\,|n+1>\ ,\quad <n|\hat{\mathcal{A}}_{-}=\sqrt{{}_{p}e_{q}(n+1)}<n+1|\\
&\qquad\qquad <n|\hat{\mathcal{A}}_{+}\hat{\mathcal{A}}_{-}|n>={}_{p}e_{q}(n)
\end{aligned} \tag{2.3}$$

From the last equality we find that the normally ordered product of the operators $\hat{\mathcal{A}}_{+}$ and $\hat{\mathcal{A}}_{-}$ (i.e. $\hat{\mathcal{A}}_{+}$ on the left and $\hat{\mathcal{A}}_{-}$ on the right) is precisely the dimensionless Hamiltonian of the quantum system $\hat{\mathcal{H}}$, respectively of the normally ordered product $\hat{\mathcal{A}}_{+}\hat{\mathcal{A}}_{-}$.

$$\hat{\mathcal{H}}|n>\equiv\hat{\mathcal{A}}_{+}\hat{\mathcal{A}}_{-}|n>={}_{p}e_{q}(n)|n> \tag{2.4}$$

These dimensionless energy eigenvalues ${}_{p}e_{q}(n)$ have the following algebraic structure:

$$_{p}e_{q}(n)\equiv n\left[{}_{p}f_{q}(n)\right]^{2}=n\frac{\prod_{j=1}^{q}\left(b_j-1+n\right)}{\prod_{i=1}^{p}\left(a_i-1+n\right)} \tag{2.5}$$

The product of these non-dimensional energy eigenvalues is

$$_{p}\rho_{q}(n)=\left[{}_{p}e_{q}(n)\right]!\equiv\prod_{s=1}^{n}{}_{p}e_{q}(s)=n!\frac{\prod_{j=1}^{q}\Gamma(b_j+n)/\Gamma(b_j)}{\prod_{i=1}^{p}\Gamma(a_i+n)/\Gamma(a_i)}=\Gamma(\boldsymbol{\mathscr{a}}/\boldsymbol{\mathscr{b}})\,\Gamma(1+n)\frac{\prod_{j=1}^{q}\Gamma(b_j+n)}{\prod_{i=1}^{p}\Gamma(a_i+n)} \tag{2.6}$$

$$\Gamma(\boldsymbol{\mathscr{a}}/\boldsymbol{\mathscr{b}})\equiv\frac{\prod_{i=1}^{p}\Gamma(a_i)}{\prod_{j=1}^{q}\Gamma(b_j)} \tag{2.7}$$

where we used the generalized factorial $\left[x(n)\right]!=x_1\,x_2\,...\,x_n$ . It has the following properties

$$\lim_{f(\hat{N})\to 1}{}_{p}\rho_{q}(n)=n!\ ,\quad {}_{p}\rho_{q}(0)=1\ ,\quad {}_{p}\rho_{q}(n+1)={}_{p}e_{q}(n+1)\,{}_{p}\rho_{q}(n) \tag{2.8}$$

The harmonic limit of newly introduced ladder operators reduces to the canonical operators, associated with the one-dimensional harmonic oscillator:

$$\lim_{\substack{p=q \\ \boldsymbol{a}=\boldsymbol{b}}} \begin{pmatrix} \hat{\mathcal{A}}_- \\ \hat{\mathcal{A}}_+ \end{pmatrix} = \lim_{{}_p f_q(\hat{\mathcal{N}}) \to 1} \begin{pmatrix} \hat{\mathcal{A}}_- \\ \hat{\mathcal{A}}_+ \end{pmatrix} = \begin{pmatrix} \hat{a} \\ \hat{a}^+ \end{pmatrix} \tag{2.9}$$

while the repeated action of the creation operator on the vacuum ket vector $|0>$ (and similarly on their hermitian conjugate $<0|$) is summarized as follows:

$$\left(\hat{\mathcal{A}}_+\right)^n |0> = \sqrt{\prod_{s=1}^{n} {}_p e_q(s)} \, |n> \equiv \sqrt{{}_p \rho_q(n)} \, |n>, \; <0| \left(\hat{\mathcal{A}}_-\right)^n = <n| \sqrt{\prod_{s=1}^{n} {}_p e_q(s)} \equiv <n| \sqrt{{}_p \rho_q(n)} \tag{2.10}$$

The operators $\hat{\mathcal{A}}_+$ and $\hat{\mathcal{A}}_-$ are not Hermitian, and their commutation relation is

$$\left[\hat{\mathcal{A}}_- \, , \; \hat{\mathcal{A}}_+\right] |n> = \left((n+1)\left([f(n+1)]\right)^2 - n\left([f(n)]\right)^2\right) |n> = \left(e(n+1) - e(n)\right) |n> \tag{2.11}$$

It should be emphasized that this choice of expression for the dimensionless energy eigenvalues (denoted as ${}_p e_q(n)$ ) and, consequently, for ${}_p \rho_q(n)$ (also referred the “structure constants”, as they determine the mathematical structure of the coherent states) is not arbitrary, since these expressions lead to the generalized hypergeometric function ${}_p F_q\left(\{a_i\}_{i=1}^{p}; \{b_j\}_{j=1}^{q}; |z|^2\right)$. This function serves as the normalization function for the most general coherent states—the generalized hypergeometric coherent states [4].

These ladder operators are nonlinear and play a role in the construction of coherent states. In this context, it is often necessary to apply normally ordering to these operators. In a previous paper, we developed a specific technique for ordering diagonal operators, which we termed the "Diagonal Operators Ordering Technique," abbreviated as DOOT [4]. This refers to expressions containing nonlinear operators, as opposed to the IWOP (Integration Within an Ordered Products) technique, which is specific to canonical operators characteristic of the one-dimensional harmonic oscillator. IWOP was introduced by Fan (see, e.g. [5] and references therein). Since canonical linear operators are a special case (a limiting case), it can be considered that IWOP is a special case of DOOT, or reciprocally, the DOOT is an extension of IWOP. Expressions falling under the scope of the DOOT formalism are enclosed within # # symbols. The main rules of the DOOT technique are as follows (for details, see paper [4]): Nonlinear creation and annihilation operators, when placed between # # symbols, are arranged in normal order (creation operators on the left, annihilation operators on the right) and are treated as *c*-numbers. They commute with one another, $\# \hat{\mathcal{A}}_+ \hat{\mathcal{A}}_- \# = \# \hat{\mathcal{A}}_- \hat{\mathcal{A}}_+ \#$. Consequently, $\# \left(\hat{\mathcal{A}}_+ \hat{\mathcal{A}}_-\right)^s \# = \# \hat{\mathcal{A}}_+^s \hat{\mathcal{A}}_-^s \#$. Moreover, in the DOOT approach, the vacuum projector is $|0><0| = \# \left[{}_p F_q\left(\{a_i\}_{i=1}^{p}; \{b_j\}_{j=1}^{q}; |z|^2\right)\right]^{-1} \#$, in other words, it is the reciprocal function of the generalized hypergeometric function. The DOOT technique simplifies calculations and manipulations involving the presence of operators in various expressions, for both systems with a discrete energy spectrum and those with a continuous spectrum [6].

## 3. Coherent states

Let us assume, as a working hypothesis, that we can define the coherent states corresponding to the matrix variable $\mathcal{Z}$ in the usual way, i. e. in the Barut-Girardello manner, that is, as eigenvectors of the annihilation operator [7], and subsequently verify whether the resulting state satisfies all the requirements for a coherent state ("Klauder's prescriptions"). According to this custom, a family of vectors in a Hilbert space can be accepted to be a family of coherent states if it satisfies a minimum set of conditions (as we shall see below) [8], [9]. From another perspective, using the usual procedure, corresponding coherent states can be defined for individual values of the complex variables $z_k$.

***Important note***: Since the Hilbert space of the variables used to construct the generalized coherent states is finite-dimensional, specifically, $d$-dimensional, it follows that we are dealing with coherent states truncated to dimension $d$. To avoid overly cumbersome formulas, we will denote the individual and global coherent states simply as $| z_k >$ and $| \mathcal{Z} >$, respectively—instead of $| z_k ; d >$ and $| \mathcal{Z} ; d >$. It should be noted, however, that in all cases these are truncated coherent states, i.e. generalized coherent states defined on the finite-dimensional Hilbert space [10], [11], [12]. Furthermore, by the notation ${}_p\mathcal{F}_q\left(|...|^2\right)$, we shall understand the generalized normalization hypergeometric polynomial for these coherent states. In principle, as we shall see below, a truncated generalized coherent state is defined as usual, but over the truncated Fock basis $\left\{| n >\right\}_{n=0}^{d-1}$, and it satisfies "Klauder's prescriptions".

Before defining a truncated coherent state, let us recall the result of the action of the annihilation operator on the vectors of the Fock basis:

$$\hat{\mathcal{A}}_- | n > = \begin{cases} 0, & n = 0 \\ \sqrt{{}_p e_q(n)} \, | n-1 >, & n = 1, 2, ..., d-1 \end{cases} \tag{3.1}$$

First, we will define the truncated coherent states corresponding to an individual complex variable $z_k$ in the Barut-Girardello manner, that is, as eigenvectors of the annihilation operator.

$$\hat{\mathcal{A}}_- | z_k > = z_k | z_k > \tag{3.2}$$

where the truncated coherent states are defined over the truncated Fock-basis vectors $\left\{| n >\right\}_{n=0}^{d-1}$.

To determine the explicit expression for truncated coherent states, let us consider their expansion in terms of the Fock basis vectors:

$$| z_k > = \sum_{n=0}^{d-1} C_n(z_k) | n > \tag{3.3}$$

Applying definition (3.2) to this relation, we have:

- for the left-hand side, after we make the change $m = n - 1$

$$\hat{\mathcal{A}}_- | z_k > = \hat{\mathcal{A}}_- \left( \sum_{n=1}^{d-1} C_n(z_k) | n > \right) = \sum_{m=0}^{d-2} C_{m+1}(z_k) \sqrt{{}_p e_q(m+1)} \, | m > \tag{3.4}$$

- for the right-hand side

$$z_k | z_k > = \sum_{m=0}^{d-1} z_k \, C_m(z_k) | m > \tag{3.5}$$

Equalizing the results for the two sides

$$\sum_{m=0}^{d-2} C_{m+1}(z_k) \sqrt{{}_p e_q(m+1)} \, | m > = \sum_{m=0}^{d-1} z_k \, C_m(z_k) | m > \tag{3.6}$$

as well as the coefficients for $m = 0, 1, ..., d-2$, we obtain

$$C_{m+1}(z_k) = C_m(z_k) \frac{z_k}{\sqrt{{}_p e_q(m+1)}} \tag{3.7}$$

For $m = d - 1$, we will have $0 = z_k \, C_{d-1}(z_k)$, from which it follows that $C_{d-1}(z_k) = 0$.

Through the recurrence process, we obtain the expression for the coefficient $C_n(z_k)$:

$$C_n(z_k) = C_0(z_k) \frac{(z_k)^n}{\sqrt{{}_p\rho_q(n)}} \quad , \quad {}_p\rho_q(n) \equiv \prod_{j=1}^{n} {}_pe_q(j) \tag{3.8}$$

The normalization condition $< z_k | z_k > = 1$ leads to the coefficient $C_0(z_k)$.

$$C_0(z_k) = \left[ \sum_{n=0}^{d-1} \frac{\left(|z_k|^2\right)^n}{{}_p\rho_q(n)} \right]^{-1/2} = \frac{1}{\sqrt{{}_p\mathcal{F}_q\left(|z_k|^2\right)}} \tag{3.9}$$

Finally, following this standard calculation procedure, the corresponding expressions for the individual truncated coherent states are obtained. Their expressions is

$$| z_k > = \frac{1}{\sqrt{{}_p\mathcal{F}_q\left(|z_k|^2\right)}} \sum_{n=0}^{d-1} \frac{(z_k)^n}{\sqrt{{}_p\rho_q(n)}} | n > \tag{3.10}$$

Since the Fock space is $d$ - dimensional, the normalization function ${}_p\mathcal{F}_q\left(|z_k|^2\right)$ is not a generalized hypergeometric function, but rather a finite series—that is, a *hypergeometric polynomial* [12]. Although we will employ a specific notation, ${}_p\mathcal{F}_q\left(|z_k|^2\right)$, this situation is implicitly understood.

Consequently, the corresponding hypergeometric polynomial of the degree $d - 1$ is

$${}_p\mathcal{F}_q\left(|z_k|^2\right) = \sum_{n=0}^{d-1} \frac{\left(|z_k|^2\right)^n}{{}_p\rho_q(n)} = \frac{1}{{}_p\rho_q(0)} + \frac{|z_k|^2}{{}_p\rho_q(1)} + \frac{\left(|z_k|^2\right)^2}{{}_p\rho_q(2)} + ... + \frac{\left(|z_k|^2\right)^{d-1}}{{}_p\rho_q(d-1)} \tag{3.11}$$

The corresponding projector is

$$| z_k >< z_k | = \frac{1}{{}_p\mathcal{F}_q\left(|z_k|^2\right)} \sum_{n=0}^{d-1} \frac{(z_k)^n}{\sqrt{{}_p\rho_q(n)}} | n > \sum_{m=0}^{d-1} \frac{(z_k^*)^m}{\sqrt{{}_p\rho_q(m)}} < m | = \frac{1}{{}_p\mathcal{F}_q\left(|z_k|^2\right)} \sum_{n=0}^{d-1} \frac{\left(|z_k|^2\right)^n}{{}_p\rho_q(n)} \mathcal{u}_n \tag{3.12}$$

The latest term is obtained using the outer product of two ket vectors, i.e. the product of two matrices (column matrix and row matrix) of the same dimensions, $| n >< m | = \mathcal{u}_n \, \delta_{nm}$.

The truncated coherent states of a single variable satisfy the completeness relation

$$\int d\mu(z_k) | z_k >< z_k | = 1 \tag{3.13}$$

By substituting the expression for the projector and assuming that the integration measure takes the form $d\mu(z_k) = \frac{d^2 z_k}{\pi} w\left(|z_k|^2\right) = \frac{d\varphi_k}{2\pi} w\left(|z_k|^2\right) h\left(|z_k|^2\right)$, we will need to determine the expression for the weight function $w\left(|z_k|^2\right)$.

$$\sum_{n,m=0}^{d-1} \frac{| n >}{\sqrt{{}_p\rho_q(n)}} \frac{< m |}{\sqrt{{}_p\rho_q(m)}} \int_0^\infty d\left(|z_k|^2\right) \frac{w\left(|z_k|^2\right)}{{}_p\mathcal{F}_q\left(|z_k|^2\right)} \int_0^{2\pi} \frac{d\varphi_k}{2\pi} (z_k)^n (z_k^*)^m = 1 \tag{3.14}$$

The result of angular integral is $\left(|z_k|^2\right)^n \delta_{nm}$. This means that we must have

$$\int_0^\infty d\left(|z_k|^2\right) \frac{w\left(|z_k|^2\right)}{{}_p\mathcal{F}_q\left(|z_k|^2\right)} \left(|z_k|^2\right)^n = {}_p\rho_q(n) \tag{3.15}$$

This is an integral that arises in the Stieltjes moment problem, and the solution is expressed in terms of a Meijer G-function [13]. Since the individual complex variables $z_k$ possess the same importance or symmetry, it is logical to assume that they have a similar integration measure, that is [24]

$$
\begin{aligned}
& d\mu\left(z_k\right) = \frac{d^2 z_k}{\pi} w\left(|z_k|^2\right) = \frac{d\varphi_k}{2\pi} d\left(|z_k|^2\right) w\left(|z_k|^2\right) = \\
& = \Gamma\left(\boldsymbol{\mathscr{a}}/\boldsymbol{\mathscr{b}}\right) \frac{d\varphi_k}{2\pi} d\left(|z_k|^2\right) G_{p,\,q+1}^{q+1,\,0}\left(|z_k|^2 \left| \begin{matrix} /\,; & \left\{a_i - 1\right\}_1^p \\ 0\,, \left\{b_j - 1\right\}_1^q\,; & / \end{matrix} \right.\right) {}_p\mathcal{F}_q\left(|z_k|^2\right)
\end{aligned}
\tag{3.16}
$$

Substituting, we will successively obtain

$$
\begin{aligned}
& \int d\mu\left(z_k\right) |z_k><z_k| = \Gamma\left(\boldsymbol{\mathscr{a}}/\boldsymbol{\mathscr{b}}\right) \int_0^\infty d\left(|z_k|^2\right) G_{p,\,q+1}^{q+1,\,0}\left(|z_k|^2 \left| \begin{matrix} /\,; & \left\{a_i - 1\right\}_1^p \\ 0\,, \left\{b_j - 1\right\}_1^q\,; & / \end{matrix} \right.\right) {}_p\mathcal{F}_q\left(|z_k|^2\right) \times \\
& \times \frac{1}{{}_p\mathcal{F}_q\left(|z_k|^2\right)} \sum_{n=0}^{d-1} \frac{|n>}{\sqrt{{}_p\rho_q(n)}} \sum_{m=0}^{d-1} \frac{<m|}{\sqrt{{}_p\rho_q(m)}} \int_0^{2\pi} \frac{d\varphi_k}{2\pi} \left(z_k\right)^n \left(z_k^*\right)^m
\end{aligned}
\tag{3.17}
$$

Since the angular integral is

$$
\int_0^{2\pi} \frac{d\varphi_k}{2\pi} \left(z_k\right)^n \left(z_k^*\right) = \left(|z_k|^2\right)^n \delta_{nm}
\tag{3.18}
$$

the above relation becomes

$$
\begin{aligned}
& \int d\mu\left(z_k\right) |z_k><z_k| = \\
& = \Gamma\left(\boldsymbol{\mathscr{a}}/\boldsymbol{\mathscr{b}}\right) \sum_{n=0}^{d-1} \frac{|n><n|}{{}_p\rho_q(n)} \left[ \int_0^\infty d\left(|z_k|^2\right) \left(|z_k|^2\right)^n G_{p,\,q+1}^{q+1,\,0}\left(|z_k|^2 \left| \begin{matrix} /\,; & \left\{a_i - 1\right\}_1^p \\ 0\,, \left\{b_j - 1\right\}_1^q\,; & / \end{matrix} \right.\right) \right]
\end{aligned}
\tag{3.19}
$$

The integral in the right bracket is of the Stieltjes moment integral type and its value must to be [13]

$$
\int_0^\infty d\left(|z_k|^2\right) \left(|z_k|^2\right)^n G_{p,\,q+1}^{q+1,\,0}\left(|z_k|^2 \left| \begin{matrix} /\,; & \left\{a_i - 1\right\}_1^p \\ 0\,, \left\{b_j - 1\right\}_1^q\,; & / \end{matrix} \right.\right) = \frac{1}{\Gamma\left(\boldsymbol{\mathscr{a}}/\boldsymbol{\mathscr{b}}\right)} {}_p\rho_q(n)
\tag{3.20}
$$

so that finally we will have

$$
\int d\mu\left(z_k\right) |z_k><z_k| = \sum_{n=0}^{d-1} |n><n| = \sum_{n=0}^{d-1} \mathcal{U}_k = I_d
\tag{3.21}
$$

In the last relation, we made use of the completeness (or closure) relation for the basis of Fock vectors $|n>$ in a Hilbert space of finite dimension $d$.

Let us now examine whether we can write the same type (form) of relations for the global variable $\mathcal{Z}$ as for the individual variables $z_k$.

For the truncated coherent states with the $d$ x $d$ matrix argument $\mathcal{Z}$, we adopt the same definition of the Barut-Girardello kind:

$$
\hat{\boldsymbol{\mathcal{A}}}_- |\mathcal{Z}> = \mathcal{Z} |\mathcal{Z}>
\tag{3.22}
$$

Moreover, any set of coherent states can be expanded in a linear combination of Fock basis vectors, so, ultimately, it is a linear combination of column matrices

$$|\mathcal{Z}>=\sum_{n=0}^{d-1} C_n(\mathcal{Z})|n> \tag{3.23}$$

Appealing to the definition of coherent states and the result of the action of the annihilation operator on the Fock vectors, we will have

$$\sum_{n=0}^{d-1} C_n(\mathcal{Z})\sqrt{e(n)}|n-1>=\mathcal{Z}\sum_{n=0}^{d-1} C_n(\mathcal{Z})|n> \tag{3.24}$$

Following the same steps as in the case of deriving the formula for the truncated coherent state associated with the variable $z_k$, we will also obtain the formula associated with the variable $\mathcal{Z}$. The result is that the Barut-Girardello truncated coherent states with the matrix argument have similar expression to the usual coherent states with single complex label variable $z_k$.

$$|\mathcal{Z}>=\frac{1}{\sqrt{{}_p\mathcal{F}_q\left(|\mathcal{Z}|^2\right)}}\sum_{n=0}^{d-1}\frac{\mathcal{Z}^n}{\sqrt{{}_p\rho_q(n)}}|n> \tag{3.25}$$

where ${}_p\mathcal{F}_q\left(|\mathcal{Z}|^2\right)$ is the generalized hypergeometric polynomial of the degree $d-1$, i.e., a generalized hypergeometric series, truncated at the term of the power $d-1$, defined as

$${}_p\mathcal{F}_q\left(|\mathcal{Z}|^2\right)=\sum_{m=0}^{d-1}\frac{\prod\limits_{i=1}^{p}(a_i)_m}{\prod\limits_{j=1}^{q}(b_j)_m}\frac{\left(|\mathcal{Z}|^2\right)^m}{m!} \tag{3.26}$$

Next, the following equality will be useful to be expressed as a polynomial of $|z_k|^2$:

$${}_p\mathcal{F}_q\left(|\mathcal{Z}|^2\right)=\sum_{n=0}^{d-1}\frac{\left(|\mathcal{Z}|^2\right)^n}{{}_p\rho_q(n)}=\sum_{n=0}^{d-1}\frac{\left(\sum\limits_{k=0}^{d-1}|z_k|^2\,u_k\right)^n}{{}_p\rho_q(n)}=\sum_{k=0}^{d-1}\left(\sum_{n=0}^{d-1}\frac{\left(|z_k|^2\right)^n}{{}_p\rho_q(n)}\right)\mathcal{u}_k=\sum_{k=0}^{d-1}{}_p\mathcal{F}_q\left(|z_k|^2\right)\mathcal{u}_k \tag{3.27}$$

On the other hand, the expression of a set of generalized coherent states is a row matrix of dimensions $d\times 1$:

$$|\mathcal{Z}>=\frac{1}{\sqrt{{}_p\mathcal{F}_q\left(|\mathcal{Z}|^2\right)}}\sum_{n=0}^{d-1}\frac{\mathcal{Z}^n}{\sqrt{{}_p\rho_q(n)}}|n>=\frac{1}{\sqrt{{}_p\mathcal{F}_q\left(|\mathcal{Z}|^2\right)}}\begin{pmatrix}\dfrac{1}{\sqrt{{}_p\rho_q(0)}}\\ \vdots\\ \dfrac{\mathcal{Z}^{d-1}}{\sqrt{{}_p\rho_q(d-1)}}\end{pmatrix} \tag{3.28}$$

while their conjugate counterpart is a row matrix of dimensions $1\times d$:

$$<\mathcal{Z}|=\frac{1}{\sqrt{{}_p\mathcal{F}_q\left(|\mathcal{Z}|^2\right)}}\sum_{n=0}^{d-1}\frac{\left(\mathcal{Z}^*\right)^n}{\sqrt{{}_p\rho_q(n)}}<n|=\frac{1}{\sqrt{{}_p\mathcal{F}_q\left(|\mathcal{Z}|^2\right)}}\begin{pmatrix}\dfrac{1}{\sqrt{{}_p\rho_q(0)}} & \cdots & \dfrac{\left(\mathcal{z}^*\right)^{d-1}}{\sqrt{{}_p\rho_q(d-1)}}\end{pmatrix} \tag{3.29}$$

Consequently, the corresponding projector is a square matrix of dimensions $d \times d$ :

$$|\mathcal{Z}><\mathcal{Z}|=\frac{1}{{}_p\mathcal{F}_q\left(|\mathcal{Z}|^2\right)}\sum_{n=0}^{d-1}\frac{\left(|\mathcal{Z}|^2\right)^n}{{}_p\rho_q(n)}\boldsymbol{u}_n=\frac{1}{{}_p\mathcal{F}_q\left(|\mathcal{Z}|^2\right)}\begin{pmatrix}\dfrac{1}{{}_p\rho_q(0)} & 0 & \ddots & 0\\ 0 & \dfrac{|\mathcal{Z}|^2}{{}_p\rho_q(1)} & \ddots & \ddots\\ \ddots & \ddots & \ddots & 0\\ 0 & 0 & \ddots & \dfrac{\left(|\mathcal{Z}|^2\right)^{d-1}}{{}_p\rho_q(d-1)}\end{pmatrix} \tag{3.30}$$

In previous relations we used Pochhammer’s symbol $(x)_m = \Gamma(x+m)/\Gamma(x)$. In addition, $\{a_i\}_{i=1}^{p} = \{a_1, a_2, ..., a_p\}$ and $\{b_j\}_{j=1}^{q} = \{b_1, b_2, ..., b_q\}$ are real numbers and $p$ and $q$ are positive integers. For it to be a hypergeometric polynomial, the infinite hypergeometric series must be interrupted; therefore, for example, the first parameter in the numerator must be $a_1 = -(d-1)$.

For the generalized hypergeometric polynomial to be defined, all $b_j$ must be non-negative integers. Otherwise, the polynomial will have a zero term in the denominator and will not be defined. If one of $a_i$ is an integer and negative (0, −1, −2, etc.), then the series has only a finite number of terms and is, in fact, a polynomial of degree $1-a_i$. In our case, the series breaks at the term of degree $d-1$.

***Note**:* The standard notation for the generalized hypergeometric function also highlights the constant quantities on which it depends, for example ${}_pF_q(a_1, a_2, ..., a_p; b_1, b_2, ..., b_q; x)$, ${}_pF_q\left(\begin{matrix}a_1, a_2, ..., a_p\\ b_1, b_2, ..., b_q\end{matrix}\,\middle|\,x\right)$, or ${}_pF_q\left(\{a_i\}_{i=1}^{p}; \{b_j\}_{j=1}^{q}; x\right)$, but in this paper, to avoid writing too long formulas, there will be no confusion there, we will use the abbreviated notation ${}_pF_q(x)$ also for truncated hypergeometric functions, i.e. hypergeometric polynomials, as ${}_p\mathcal{F}_q(x)$.

In terms of mathematical structure, this expression is identical with that for generalized coherent states. For this fact we could have adopted as a working hypothesis from the start. To verify the validity of this hypothesis, it is necessary to demonstrate that this expression satisfies all the minimal criteria for a set of coherent states, as formulated by Klauder ("Klauder's prescriptions") [8].

Coherent states depend continuously on the label variable $\mathcal{Z}$. Continuity in the variable $\mathcal{Z}$ is evident if we calculate the limit of the norm of the difference between the coherent states corresponding to the variables $\mathcal{Z}$ and $\mathcal{Z}'$ :

$$\lim_{\mathcal{Z}'\to\mathcal{Z}} \|\ |\mathcal{Z}>-|\mathcal{Z}'>\| = \lim_{\mathcal{Z}'\to\mathcal{Z}} \sqrt{2}\sqrt{1-\mathrm{Re}<\mathcal{Z}'|\mathcal{Z}>} \to 0 \tag{3.31}$$

It is useful to note that we can write

$$
\begin{aligned}
&\sum_{n=0}^{d-1} \frac{\mathcal{Z}^n}{\sqrt{{}_p\rho_q(n)}} |n> = \sum_{n=0}^{d-1} \frac{\sum_{k=0}^{d-1} (z_k)^n u_k}{\sqrt{{}_p\rho_q(n)}} |n> = \sum_{k=0}^{d-1} \left( \sum_{n=0}^{d-1} \frac{(z_k)^n}{\sqrt{{}_p\rho_q(n)}} |n> \right) u_k = \\
&= \sum_{k=0}^{d-1} \sqrt{{}_p\mathcal{F}_q\left(|z_k|^2\right)} \left( \frac{1}{\sqrt{{}_p\mathcal{F}_q\left(|z_k|^2\right)}} \sum_{n=0}^{d-1} \frac{(z_k)^n}{\sqrt{{}_p\rho_q(n)}} \right) u_k = \sum_{k=0}^{d-1} \sqrt{{}_p\mathcal{F}_q\left(|z_k|^2\right)} \, |z_k> u_k
\end{aligned} \tag{3.32}
$$

Using the notation

$$
\mathcal{P}_k^{(p\ q)} \equiv \frac{\sqrt{{}_p\mathcal{F}_q\left(|z_k|^2\right)}}{\sqrt{{}_p\mathcal{F}_q\left(|\mathcal{Z}|^2\right)}} \tag{3.33}
$$

we can write the coherent states of the total variable $\mathcal{Z}$ as a linear combination of coherent states corresponding to the partial variables $z_k$ :

$$
|\mathcal{Z}> = \sum_{k=0}^{d-1} \mathcal{P}_k^{(p\ q)} |z_k> u_k \tag{3.34}
$$

that is, it is also in matrix form of dimensions $d \times d$ :

$$
|\mathcal{Z}> = \begin{pmatrix}
\mathcal{P}_0^{(p\ q)} |z_0> & 0 & \ddots & 0 \\
0 & \mathcal{P}_1^{(p\ q)} |z_1> & \ddots & \ddots \\
\ddots & \ddots & \ddots & 0 \\
0 & 0 & \ddots & \mathcal{P}_{d-1}^{(p\ q)} |z_{d-1}>
\end{pmatrix} \tag{3.35}
$$

Correspondingly, the adjoint vector of the coherent state $|\mathcal{Z}>$ is

$$
<\mathcal{Z}| = \frac{1}{\sqrt{{}_p\mathcal{F}_q\left(|\mathcal{Z}|^2\right)}} \sum_{n=0}^{d-1} \frac{\left(\mathcal{Z}^*\right)^n}{\sqrt{{}_p\rho_q(n)}} <n| \tag{3.36}
$$

Using the general formula (1.15), we note the identity between the normalization functions

$$
{}_p\mathcal{F}_q\left(|\mathcal{Z}|^2\right) = \sum_{k=0}^{d-1} {}_p\mathcal{F}_q\left(|z_k|^2\right) u_k \quad , \qquad \sum_{k=0}^{d-1} \frac{{}_p\mathcal{F}_q\left(|z_k|^2\right)}{{}_p\mathcal{F}_q\left(|\mathcal{Z}|^2\right)} u_k = 1 \tag{3.37}
$$

This means that the hypergeometric polynomial characterizing truncated coherent states with a matrix argument can be written as an overlay of hypergeometric polynomials characterizing individual coherent states, which have the complex variables $z_k$ as argument.

Written in another manner, since $|\mathcal{Z}|^2 = \sum_{k=0}^{d-1} |z_k|^2 u_k$, the above relation becomes, due to the property of $u_k$ :

$$
{}_p\mathcal{F}_q\left( \sum_{k=0}^{d-1} |z_k|^2 u_k \right) = \sum_{k=0}^{d-1} {}_p\mathcal{F}_q\left(|z_k|^2\right) u_k \tag{3.38}
$$

This is, in fact, Cauchy's functional equation for the case of multiple variables [14].

In matrix form, this relationship is written as follows

$$_p\mathcal{F}_q\left(|\mathcal{Z}|^2\right) \equiv {}_p\mathcal{F}_q\left(\sum_{k=0}^{d-1}|z_k|^2\, u_k\right) = \begin{pmatrix} {}_p\mathcal{F}_q\left(|z_0|^2\right) & 0 & \ddots & 0 \\ 0 & {}_p\mathcal{F}_q\left(|z_1|^2\right) & \ddots & \ddots \\ \ddots & \ddots & \ddots & 0 \\ 0 & 0 & \ddots & {}_p\mathcal{F}_q\left(|z_{d-1}|^2\right) \end{pmatrix} \tag{3.39}$$

Using the property $u_k u_m = u_k\, \delta_{km}$, the projector of the coherent states with matrix argument is

$$|\mathcal{Z}><\mathcal{Z}| = \sum_{k=0}^{d-1}\left[\mathcal{P}_k^{(p\ q)}\right]^2 |z_k><z_k|\, u_k = \sum_{k=0}^{d-1} \frac{{}_p\mathcal{F}_q\left(|z_k|^2\right)}{{}_p\mathcal{F}_q\left(|\mathcal{Z}|^2\right)} |z_k><z_k|\, u_k \tag{3.40}$$

Considering equality

$$\left(\mathcal{Z}^*\mathcal{Z}'\right)^n = \sum_{k=0}^{d-1}\left(z_k{}^*\right)^n \sum_{k'=0}^{d-1}\left(z'_{k'}\right)^n u_k u_{k'} = \sum_{k=0}^{d-1}\left(z_k{}^* z'_k\right)^n u_k \tag{3.41}$$

we can express easily the overlap of two coherent states is

$$<\mathcal{Z}|\mathcal{Z}'> = \frac{\displaystyle\sum_{n,m=0}^{d-1} \frac{\left(\mathcal{Z}^*\right)^n\left(\mathcal{Z}\right)^m}{\sqrt{{}_p\rho_q(n)\,{}_p\rho_q(m)}} <n|m>}{\sqrt{{}_p\mathcal{F}_q\left(|\mathcal{Z}|^2\right){}_p\mathcal{F}_q\left(|\mathcal{Z}'|^2\right)}} = \frac{{}_p\mathcal{F}_q\left(\mathcal{Z}\mathcal{Z}'\right)}{\sqrt{{}_p\mathcal{F}_q\left(|\mathcal{Z}|^2\right){}_p\mathcal{F}_q\left(|\mathcal{Z}'|^2\right)}} \tag{3.42}$$

For $\mathcal{Z} = \mathcal{Z}'$, the relation reduces to unity.

Let us now construct the coherent states that take a $d \times d$ diagonal matrix with complex variable elements as their argument in the Klauder-Perelomov manner. In this case the normalized coherent states are the result of the action of the displacement operator on the vacuum state $|0>$ [15]:

$$|\mathcal{Z}>_{KP} = \frac{1}{\sqrt{N\left(|\mathcal{Z}|^2\right)}} \#\exp\left(\mathcal{Z}\hat{\mathcal{A}}_+ - \mathcal{Z}^*\hat{\mathcal{A}}_-\right)\#|0> = \frac{1}{\sqrt{N\left(|\mathcal{Z}|^2\right)}} \exp\left(\mathcal{Z}\hat{\mathcal{A}}_+\right)|0> \tag{3.43}$$

The second equality was obtained in a context where, within the DOOT formalism, the two operators commute $\#\hat{\mathcal{A}}_+\hat{\mathcal{A}}_-\# = \#\hat{\mathcal{A}}_-\hat{\mathcal{A}}_+\#$ [4]. Therefore, we can apply the Baker-Campbell-Hausdorff (BCH) formula. [16].

$$\begin{aligned} \#\exp\left(\mathcal{Z}\hat{\mathcal{A}}_+ - \mathcal{Z}^*\hat{\mathcal{A}}_-\right)\# = \#\exp\left(\mathcal{Z}\hat{\mathcal{A}}_+\right)\exp\left(-\mathcal{Z}^*\hat{\mathcal{A}}_-\right)\exp\left(\frac{1}{2}|\mathcal{Z}|^2\left[\hat{\mathcal{A}}_+\,,\ \hat{\mathcal{A}}_-\right]\right)\# = \\ = \#\exp\left(\mathcal{Z}\hat{\mathcal{A}}_+\right)\exp\left(-\mathcal{Z}^*\hat{\mathcal{A}}_-\right)\# \end{aligned} \tag{3.44}$$

Furthermore, because, when the annihilation operator is applied to the vacuum state, does not alter it, $\hat{\mathcal{A}}_-|0> = |0>$. Consequently, we no longer need to use the signs $\#...\#$ .

First, let us expand the remaining exponential into a power series and repeatedly act on the vacuum state with the creation operator $\hat{\mathcal{A}}_+$ .

$$\exp\left(\mathcal{Z}\hat{\mathcal{A}}_+\right)|0> = \sum_{n=0}^{\infty}\frac{\mathcal{Z}^n}{n!}\left(\hat{\mathcal{A}}_+\right)^n|0> = \sum_{n=0}^{d-1}\frac{\mathcal{Z}^n}{n!}\sqrt{{}_p\rho_q(n)}\,|n> = \sum_{n=0}^{d-1}\frac{\mathcal{Z}^n}{\sqrt{{}_q\rho_p(n)}}|n> \tag{3.45}$$

We observe that, on the one hand, the exponential series is truncated at the term with the power $d-1$, because we have only $n = 0, 1, ..., d-1$. On the other hand, we have introduced a new notation:

$$ {}_q\rho_p(n) \equiv \frac{(n!)^2}{{}_p\rho_q(n)} \tag{3.46} $$

The Klauder-Perelomov coherent states then becomes

$$ |\mathcal{Z}>_{KP} = \frac{1}{\sqrt{N\left(|\mathcal{Z}|^2\right)}} \sum_{n=0}^{d-1} \frac{\mathcal{Z}^n}{\sqrt{{}_q\rho_p(n)}} |n> \tag{3.47} $$

The normalization function $N\left(|\mathcal{Z}|^2\right)$ is determined as usual, from the normalization condition of the coherent states ${}_{KP}<\mathcal{Z}|\mathcal{Z}>_{KP}=1$. The complex conjugate coherent states of the Klauder-Perelomov type are

$$ <\mathcal{Z}|_{KP} = \frac{1}{\sqrt{N\left(|\mathcal{Z}|^2\right)}} \sum_{n=0}^{d-1} \frac{\left(\mathcal{Z}^*\right)^n}{\sqrt{{}_q\rho_p(n)}} <n| \tag{3.48} $$

$$ \begin{aligned} &{}_{KP}<\mathcal{Z}|\mathcal{Z}>_{KP} = \frac{1}{N\left(|\mathcal{Z}|^2\right)} \sum_{n=0}^{d-1} \frac{\left(|\mathcal{Z}|^2\right)^n}{{}_q\rho_p(n)} = \frac{1}{N\left(|\mathcal{Z}|^2\right)} \sum_{n=0}^{d-1} \frac{1}{{}_q\rho_p(n)} \left( \sum_{k=0}^{d-1} \left(|z_k|^2\right)^n u_k \right) = \\ &= \frac{1}{N\left(|\mathcal{Z}|^2\right)} \sum_{k=0}^{d-1} \left( \sum_{n=0}^{d-1} \frac{\left(|z_k|^2\right)^n}{{}_q\rho_p(n)} \right) u_k = \frac{1}{N\left(|\mathcal{Z}|^2\right)} \sum_{k=0}^{d-1} {}_q\mathcal{F}_p\left(|z_k|^2\right) |z_k> u_k = \frac{1}{N\left(|\mathcal{Z}|^2\right)} {}_q\mathcal{F}_p\left(|\mathcal{Z}|^2\right) = 1 \end{aligned} \tag{3.49} $$

Using this relation we obtain the expression for the normalization function as ${}_q\mathcal{F}_p\left(|\mathcal{Z}|^2\right)$, i.e. the hypergeometric polynomial of degree $d-1$, but with coefficients "reversed" compared to the case of Barut-Girardello-type truncated coherent states, as a consequence of duality of Barut-Girardello and Klauder-Perelomov coherent states, see e.g. [17].

$$ N\left(|\mathcal{Z}|^2\right) = {}_q\mathcal{F}_p\left( \{b_j\}_{j=1}^{q} ; \{a_i\}_{i=1}^{p} ; |\mathcal{Z}|^2 \right) \equiv {}_q\mathcal{F}_p\left(|\mathcal{Z}|^2\right) \tag{3.50} $$

or, by definition, in the expanded manner

$$ {}_q\mathcal{F}_p\left(|\mathcal{Z}|^2\right) \equiv {}_q\mathcal{F}_p\left( \{b_j\}_{j=1}^{q} ; \{a_i\}_{i=1}^{p} ; |\mathcal{Z}|^2 \right) = \sum_{n=0}^{d-1} \frac{\prod\limits_{j=1}^{q} (b_j)_n}{\prod\limits_{i=1}^{p} (a_i)_n} \frac{\left(|\mathcal{Z}|^2\right)^n}{n!} \equiv \sum_{n=0}^{d-1} \frac{\left(|\mathcal{Z}|^2\right)^n}{{}_q\rho_p(n)} \tag{3.51} $$

Consequently, the expression for the expansion of Klauder-Perelomov truncated coherent states with respect to the Fock vectors is

$$ |\mathcal{Z}>_{KP} = \frac{1}{\sqrt{{}_q\mathcal{F}_p\left(|\mathcal{Z}|^2\right)}} \sum_{n=0}^{d-1} \frac{(\mathcal{Z})^n}{\sqrt{{}_q\rho_p(n)}} |n> \tag{3.52} $$

Given that the Klauder-Perelomov coherent states for the complex variable $z_k$ are defined in a similar way, that is,

$$ |z_k>_{KP} = \frac{1}{\sqrt{{}_q\mathcal{F}_p\left(|z_k|^2\right)}} \sum_{n=0}^{d-1} \frac{(z_k)^n}{\sqrt{{}_q\rho_p(n)}} |n> \tag{3.53} $$

as before, we can successively write the following relation:

$$ \sum_{k=0}^{d-1} \frac{(z_k)^n}{\sqrt{{}_q\rho_p(n)}} u_k = \sqrt{{}_q\mathcal{F}_p\left(|z_k|^2\right)} \frac{1}{\sqrt{{}_q\mathcal{F}_p\left(|z_k|^2\right)}} \sum_{k=0}^{d-1} \frac{(z_k)^n}{\sqrt{{}_q\rho_p(n)}} u_k = \sqrt{{}_q\mathcal{F}_p\left(|z_k|^2\right)} |z_k>_{KP} u_k \tag{3.54} $$

Similarly, using the new notation for the Klauder-Perelomov weight function

$$\mathcal{P}_k^{(q\ p)} \equiv \frac{\sqrt{{}_q\mathcal{F}_p\left(|z_k|^2\right)}}{\sqrt{{}_q\mathcal{F}_p\left(|\mathcal{Z}|^2\right)}} \tag{3.55}$$

we can write the coherent states of the total variable $\mathcal{Z}$ as a linear expansion of coherent states corresponding to the partial variables $z_k$ :

$$|\mathcal{Z}>_{KP} = \sum_{k=0}^{d-1} \mathcal{P}_k^{(q\ p)} |z_k>_{KP}\, \mathcal{u}_k \tag{3.56}$$

It can be seen that, from a mathematical point of view, the two types of coherent states, Barut-Girardello and Klauder-Perelomov, respectively, have the same mathematical structure. The difference lies in the interchange of the indices $p$ and $q$, as well as the sets of numbers $\{a_i\}_1^p \equiv a_1, a_2, ..., a_p$ and $\{b_j\}_1^q \equiv b_1, b_2, ..., b_q$. This is a consequence of the dual character of the two types of coherent states (see, e.g., [17]). The physical interpretation of this duality is the following: the nonlinear coherent states generated by the nonlinear operators are equivalent from a physical point of view (i.e. from the point of view of calculating the expected average values). This is another consequence of the duality between Barut-Girardello and Klauder-Perelomov coherent states.

For this reason, we will only deal with Barut-Girardello type CSs, without writing the lower index BG, that is $|\mathcal{Z}>_{BG} \equiv |\mathcal{Z}>$, respectively for Klauder-Perelomov type CSs as $|\mathcal{Z}>_{KP} \equiv |\mathcal{Z}>$. For Klauder-Perelomov type CSs we will use the subscript KP only in certain specific situations that might otherwise lead to confusion.

The dual definition of the Barut-Girardello coherent states is

$$<\mathcal{Z}|\hat{\mathcal{A}}_+ = \mathcal{Z}^* <\mathcal{Z}| \tag{3.57}$$

By implication this means that the vectors ket $|\mathcal{Z}>$ are eigenvectors *only* of the annihilation operator $\hat{\mathcal{A}}_-$, and the vectors bra $<\mathcal{Z}|$ are eigenvectors *only* of the creation operator $\hat{\mathcal{A}}_+$, because $\left(\hat{\mathcal{A}}_-\right)^+ = \hat{\mathcal{A}}_+$, and $\left(\hat{\mathcal{A}}_+\right)^+ = \hat{\mathcal{A}}_-$. From here we can easily deduce the expected average values of the integer powers of these operators:

$$<\left(\hat{\mathcal{A}}_-\right)^s>_{\mathcal{Z}} \equiv <\mathcal{Z}|\left(\hat{\mathcal{A}}_-\right)^s|\mathcal{Z}> = \mathcal{Z}^s \quad , \quad <\left(\hat{\mathcal{A}}_+\right)^s>_{\mathcal{Z}} \equiv <\mathcal{Z}|\left(\hat{\mathcal{A}}_+\right)^s|\mathcal{Z}> = \left(\mathcal{Z}^*\right)^s \tag{3.58}$$

$$<\#\left(\hat{\mathcal{A}}_+\hat{\mathcal{A}}_-\right)^s\#>_{\mathcal{Z}} \equiv \#\left[<\mathcal{Z}|\left(\hat{\mathcal{A}}_+\right)^s\right]\left[\left(\hat{\mathcal{A}}_-\right)^s|\mathcal{Z}>\right]\# = \left(|\mathcal{Z}|^2\right)^s \tag{3.59}$$

In order to be considered as coherent states, the vectors $<\mathcal{Z}|$ must fulfill the following minimal conditions, according to Klauder prescriptions [8]:

(I) It can be normalized, but non-orthogonal. In order to demonstrate this property, we calculate the overlap of two coherent states with matrix argument:

$$<\mathcal{Z}|\mathcal{Z}'> = \frac{{}_p\mathcal{F}_q\left(\mathcal{Z}\mathcal{Z}'\right)}{\sqrt{{}_p\mathcal{F}_q\left(|\mathcal{Z}|^2\right){}_p\mathcal{F}_q\left(|\mathcal{Z}'|^2\right)}} \tag{3.60}$$

For standard coherent states (i.e., those whose argument is a single complex variable) are normalized and non-orthogonal. Using these properties, the previous relationship becomes

$$<\mathcal{Z}|\mathcal{Z}'> = \sum_{k=0}^{d-1} \mathcal{P}_k^{(p\ q)}\left(|z_k|^2\right)\mathcal{P}_k^{(p\ q)}\left(|z_k'|^2\right)<z_k|z_k'>\mathcal{u}_k = \begin{cases} 1 & z_k = z_k' & \text{normalization} \\ \neq 0 & z_k \neq z_k' & \text{non-orthogonality} \end{cases} \tag{3.61}$$

Particularly, the normalization $<\mathcal{Z}|\mathcal{Z}>=1$ is achieved because

$$\sum_{k=0}^{d-1}\left[\mathcal{P}_k^{(p\ q)}\left(|z_k|^2\right)\right]^2 u_k = \sum_{k=0}^{d-1}\left[\frac{\sum_{m=0}^{d-1} {}_p\mathcal{F}_q\left(|z_m|^2\ u_m\right)}{{}_p\mathcal{F}_q\left(|\mathcal{Z}|^2\right)}\right] u_k = \sum_{k=0}^{d-1}\left[\frac{{}_p\mathcal{F}_q\left(|\mathcal{Z}|^2\right)}{{}_p\mathcal{F}_q\left(|\mathcal{Z}|^2\right)}\right] u_k = \sum_{k=0}^{d-1} u_k = I_d \tag{3.62}$$

Summarizing this result, we can write

$$<\mathcal{Z}|\mathcal{Z}'>=\begin{cases} I_d & \mathcal{Z}=\mathcal{Z}' \quad \text{normalization} \\ \neq 0 & \mathcal{Z}\neq\mathcal{Z}' \quad \text{non-orthogonality} \end{cases} \tag{3.63}$$

where $I_d$ is the identity matrix of dimension $d$.

(II) Be continuous in the label variable, i.e. continuous in all individual label variables, that is if $\mathcal{Z}'\to\mathcal{Z}$, then we must have

$$\lim_{\mathcal{Z}'\to\mathcal{Z}} ||\,|\mathcal{Z}'>-|\mathcal{Z}>\,|| = \lim_{\mathcal{Z}'\to\mathcal{Z}}\left(2-<\mathcal{Z}|\mathcal{Z}'>-<\mathcal{Z}'|\mathcal{Z}>\right)=0 \tag{3.64}$$

because

$$\lim_{\mathcal{Z}'\to\mathcal{Z}}<\mathcal{Z}|\mathcal{Z}'>=\lim_{\substack{\mathcal{Z}'\to\mathcal{Z}\\ z_k'\to z_k}}\sum_{k=0}^{d-1}\mathcal{P}_k^{(p\ q)}\left(|z_k|^2\right)\mathcal{P}_k^{(p\ q)}\left(|z_k'|^2\right)<z_k|z_k'>u_k=1 \tag{3.65}$$

(III) To fulfill the overcomplete relation, i.e. to solve the unity operator

$$\int d\mu(\mathcal{Z})\,|\mathcal{Z}><\mathcal{Z}|=1 \tag{3.66}$$

where $d\mu(\mathcal{Z})=\dfrac{d^2\mathcal{Z}}{\pi}W\left(|\mathcal{Z}|^2\right)$ is the integration measure which must be unique with a positive weight function $W\left(|\mathcal{Z}|^2\right)$.

$$\int\frac{d^2\mathcal{Z}}{\pi}W\left(|\mathcal{Z}|^2\right)|\mathcal{Z}><\mathcal{Z}|=\int_0^\infty d\left(|\mathcal{Z}|^2\right)W\left(|\mathcal{Z}|^2\right)\int_0^{2\pi}\frac{d\varphi_Z}{2\pi}\,|\mathcal{Z}><\mathcal{Z}|=1 \tag{3.67}$$

$$\int_0^{2\pi}\frac{d\varphi_Z}{2\pi}\,|\mathcal{Z}><\mathcal{Z}|=\frac{\sum_{n,m=0}^{d-1}\dfrac{|n><m|}{\sqrt{{}_q\rho_p(n)\,{}_q\rho_p(m)}}}{{}_q\mathcal{F}_p\left(|\mathcal{Z}|^2\right)}\int_0^{2\pi}\frac{d\varphi_Z}{2\pi}\mathcal{Z}^n\left(\mathcal{Z}^*\right)^m=\frac{1}{{}_q\mathcal{F}_p\left(|\mathcal{Z}|^2\right)}\sum_{n=0}^{d-1}\frac{\left(|\mathcal{Z}|^2\right)^n}{{}_q\rho_p(n)}|n><n| \tag{3.68}$$

$$\int\frac{d^2\mathcal{Z}}{\pi}W\left(|\mathcal{Z}|^2\right)|\mathcal{Z}><\mathcal{Z}|=\sum_{n=0}^{d-1}\frac{1}{{}_q\rho_p(n)}|n><n|\int_0^\infty d\left(|\mathcal{Z}|^2\right)\frac{W\left(|\mathcal{Z}|^2\right)}{{}_q\mathcal{F}_p\left(|\mathcal{Z}|^2\right)}\left(|Z|^2\right)^n=1 \tag{3.69}$$

$$\int_0^\infty d\left(|\mathcal{Z}|^2\right)\frac{W\left(|\mathcal{Z}|^2\right)}{{}_q\mathcal{F}_p\left(|\mathcal{Z}|^2\right)}\left(|Z|^2\right)^n={}_q\rho_p(n)=\Gamma(\boldsymbol{a}/\boldsymbol{b})\,\Gamma(1+n)\frac{\prod_{j=1}^{q}\Gamma\left(b_j+n\right)}{\prod_{i=1}^{p}\Gamma\left(a_i+n\right)} \tag{3.70}$$

Let us assume that the global weight function $W\left(|\mathcal{Z}|^2\right)$ also possesses a structure similar to the weight function corresponding to the coherent states labeled by the complex variable $z_k$:

$$W\left(|\mathcal{Z}|^2\right)=G_{p,\,q+1}^{q+1,0}\left(|\mathcal{Z}|^2\left|\begin{matrix} /\ ; & \{a_i-1\}_1^p \\ 0\,,\{b_j-1\}_1^q\ ; & / \end{matrix}\right.\right){}_p\mathcal{F}_q\left(|\mathcal{Z}|^2\right) \tag{3.71}$$

To demonstrate this, we will make use of the integral representation of Meijer's G-functions, i.e. a Mellin-Barnes contour integral in the complex plane [13], [18]:

$$G_{p,\,q+1}^{q+1,0}\left(|\mathcal{Z}|^2 \left| \begin{matrix} /\,; & \{a_i-1\}_1^p \\ 0\,,\{b_j-1\}_1^q\,; & / \end{matrix} \right.\right) = \frac{1}{2\pi \mathrm{i}} \int_{\mathcal{L}} \frac{\Gamma(-s)\prod_{j=1}^{q}\Gamma(b_j-1-s)}{\prod_{i=1}^{p}\Gamma(a_i-1-s)} \left(|\mathcal{Z}|^2\right)^s ds =$$

$$= \left[ \frac{1}{2\pi \mathrm{i}} \int_{\mathcal{L}} \frac{\Gamma(-s)\prod_{j=1}^{q}\Gamma(b_j-1-s)}{\prod_{i=1}^{p}\Gamma(a_i-1-s)} \sum_{k=0}^{d-1} \left(|z_k|^2\right)^s ds \right] \mathcal{U}_k = \sum_{k=0}^{d-1} G_{p,\,q+1}^{q+1,0}\left(|z_k|^2 \left| \begin{matrix} /\,; & \{a_i-1\}_1^p \\ 0\,,\{b_j-1\}_1^q\,; & / \end{matrix} \right.\right) \mathcal{U}_k \tag{3.72}$$

Finally, we obtain that Meijer's G-functions for the individual complex variables $z_k$ are precisely the elements of the diagonal matrix:

$$G_{p,\,q+1}^{q+1,0}\left(|\mathcal{Z}|^2 \left| \begin{matrix} /\,; & \{a_i-1\}_1^p \\ 0\,,\{b_j-1\}_1^q\,; & / \end{matrix} \right.\right) = \sum_{k=0}^{d-1} G_{p,\,q+1}^{q+1,0}\left(|z_k|^2 \left| \begin{matrix} /\,; & \{a_i-1\}_1^p \\ 0\,,\{b_j-1\}_1^q\,; & / \end{matrix} \right.\right) \mathcal{U}_k \tag{3.73}$$

Consequently, the integration measure related to the global variable $\mathcal{Z}$ will be

$$d\mu(\mathcal{Z}) = \frac{d^2\mathcal{Z}}{\pi} W\left(|\mathcal{Z}|^2\right) = \sum_{k=0}^{d-1} d\mu(z_k)\,\mathcal{U}_k = \sum_{k=0}^{d-1} \frac{d\varphi_k}{2\pi}\, d\left(z_k|^2\right) w\left(|z_k|^2\right) \mathcal{U}_k \tag{3.74}$$

Because the matrices $z_k$ are idempotent, only terms with the same index (for example, $k$ ) can couple (meaning only these are non-zero), such that the completeness relation becomes

$$\begin{aligned} &\int d\mu(\mathcal{Z})\,|\mathcal{Z}><\mathcal{Z}| = \sum_{k=0}^{d-1} d\mu(z_k)\,\mathcal{U}_k \sum_{m=0}^{d-1} \left[\mathcal{P}_k^{(p\,q)}\right]^2 |z_m><z_m|\,\mathcal{U}_m = \\ &= \sum_{k=0}^{d-1} d\mu(z_k) \sum_{m=0}^{d-1} \left[\mathcal{P}_k^{(p\,q)}\right]^2 |z_m><z_m|\,\mathcal{U}_k\,\delta_{km} = \sum_{k=0}^{d-1} \left[\mathcal{P}_k^{(p\,q)}\right]^2 \left[\int d\mu(z_k)|z_k><z_k|\right] \mathcal{U}_k = \\ &= \sum_{k=0}^{d-1} \left[\mathcal{P}_k^{(p\,q)}\right]^2 \mathcal{U}_k = I_d \end{aligned} \tag{3.75}$$

So, since $|\mathcal{Z}>$ satisfies all the requirements imposed on coherent states, the expressions of Eqs. (3.25) and (3.52) can rightly be called "truncated coherent states having as argument square diagonal matrices of complex variables".

Mathematical expectation of operator $\hat{O}$ in the truncated coherent states representation is

$$<\hat{O}>_{\mathcal{Z}} \equiv <\mathcal{Z}|\,\hat{O}\,|\mathcal{Z}> = \frac{1}{{}_p\mathcal{F}_q\left(|\mathcal{Z}|^2\right)} \sum_{n,m=0}^{d-1} \frac{\left(\mathcal{Z}^*\right)^n \left(\mathcal{Z}\right)^m}{\sqrt{{}_p\rho_q(n)}\sqrt{{}_p\rho_q(m)}} <n|\hat{O}|m> \tag{3.76}$$

Due to the relation

$$\left(\mathcal{Z}^*\right)^n \left(\mathcal{Z}\right)^m = \sum_{k=0}^{d-1} \left(z^*\right)_k^n \mathcal{U}_k^n \sum_{j=0}^{d-1} z_j^m\,\mathcal{U}_j^m = \sum_{k=0}^{d-1} \left(|z_k|^2\right)^n \mathcal{U}_k \tag{3.77}$$

ultimately, we find that only the diagonal elements of the operator $\hat{\boldsymbol{\mathcal{O}}}$ contribute to the expected value in the coherent state representation $|\mathcal{Z}>$, the off-diagonal being zero, i.e.

$$
\begin{aligned}
&<\mathcal{Z}|\hat{\boldsymbol{\mathcal{O}}}|\mathcal{Z}>=\frac{1}{{}_p\mathcal{F}_q\left(|\mathcal{Z}|^2\right)}\sum_{n=0}^{d-1}\frac{\sum_{k=0}^{d-1}\left(|z_k|^2\right)^n u_k}{{}_p\rho_q(n)}<n|\hat{\boldsymbol{\mathcal{O}}}|n>= \\
&=\sum_{k=0}^{d-1}\left[\mathcal{P}_k^{(p\,q)}\right]^2\left[\frac{1}{{}_p\mathcal{F}_q\left(|z_k|^2\right)}\sum_{n=0}^{d-1}\frac{\left(|z_k|^2\right)^n}{{}_p\rho_q(n)}<n|\hat{\boldsymbol{\mathcal{O}}}|n>\right]u_k=\sum_{k=0}^{d-1}\left[\mathcal{P}_k^{(p\,q)}\right]^2<z_k|\hat{\boldsymbol{\mathcal{O}}}|z_k>u_k
\end{aligned}
\tag{3.78}
$$

The mathematical expectation of the normal ordered product of creation and annihilation operators, according to the DOOT technique are:

$$
<\#\left(\hat{\boldsymbol{\mathcal{A}}}_+\hat{\boldsymbol{\mathcal{A}}}_-\right)^s\#>_{\mathcal{Z}}=\frac{1}{{}_p\mathcal{F}_q\left(|\mathcal{Z}|^2\right)}\sum_{n=0}^{d-1}\frac{\left(|\mathcal{Z}|^2\right)^n}{{}_p\rho_q(n)}<n|\#\left(\hat{\boldsymbol{\mathcal{A}}}_+\hat{\boldsymbol{\mathcal{A}}}_-\right)^s\#|n>=\frac{1}{{}_p\mathcal{F}_q\left(|\mathcal{Z}|^2\right)}\sum_{n=0}^{d-1}\frac{\left(|\mathcal{Z}|^2\right)^n}{{}_p\rho_q(n)}\left[e(n)\right]^s
\tag{3.79}
$$

If the operator $\hat{\boldsymbol{\mathcal{O}}}$ is diagonal in the Fock vectors basis, that is

$$
<n|\hat{\boldsymbol{\mathcal{O}}}|n>=O(n)=\sum_j c_j\,n^j
\tag{3.80}
$$

then, we will have

$$
\begin{aligned}
&<\hat{\boldsymbol{\mathcal{O}}}>_{\mathcal{Z}}\equiv<\mathcal{Z}|\hat{\boldsymbol{\mathcal{O}}}|\mathcal{Z}>=\frac{1}{{}_p\mathcal{F}_q\left(|\mathcal{Z}|^2\right)}\sum_j c_j\left(\sum_{n=0}^{d-1}n^j\frac{\left(|\mathcal{Z}|^2\right)^n}{{}_p\rho_q(n)}\right)= \\
&=\frac{1}{{}_p\mathcal{F}_q\left(|\mathcal{Z}|^2\right)}\sum_j c_j\left(|\mathcal{Z}|^2\frac{\partial}{\partial|\mathcal{Z}|^2}\right)^j\left(\sum_{n=0}^{d-1}\frac{\left(|\mathcal{Z}|^2\right)^n}{{}_p\rho_q(n)}\right)=\frac{1}{{}_p\mathcal{F}_q\left(|\mathcal{Z}|^2\right)}O\left(|\mathcal{Z}|^2\frac{\partial}{\partial|\mathcal{Z}|^2}\right){}_p\mathcal{F}_q\left(|\mathcal{Z}|^2\right)
\end{aligned}
\tag{3.81}
$$

This result is interpreted as follows: if we need to calculate the mathematical expectation, in the representation $\left\{|\mathcal{Z}>\right\}$ of an operator whose eigenvalue in the Fock basis depends on the principal quantum number $n$, that is, $O(n)$, then the result is obtained simply by making the substitution $n\Leftrightarrow|\mathcal{Z}|^2\frac{\partial}{\partial|\mathcal{Z}|^2}$, respectively $O(n)\Leftrightarrow O\left(|\mathcal{Z}|^2\frac{\partial}{\partial|\mathcal{Z}|^2}\right)$.

## 4. Nonclassical properties

We begin the examination of the properties of truncated coherent states $|\mathcal{Z}>$ by calculating the value of the Mandel parameter $\boldsymbol{Q}_M$. Thus, it is possible to determine the statistic nature of coherent states, that is, the type of distribution they obey: sub-Poissonian (if $\boldsymbol{Q}_M<0$), Poissonian (if $\boldsymbol{Q}_M=0$), or super-Poissonian (if $\boldsymbol{Q}_M>0$). The Mandel parameter was introduced in quantum optics in order to measures how much the photon-number distribution of a light source deviates from a Poisson distribution [19].

For the canonical coherent states, the number operator is defined as the normal ordered product of creation and annihilation operators $\hat{\mathcal{N}} = \hat{a}^{+}\hat{a}$ with the eigenequation $\hat{\mathcal{N}} | n >= n | n >$. The generalization of this definition follows the same rule, although the literature notes that a proper understanding of the generalization of the Mandel parameter is still a work in progress [20]. So, the generalized number operator and their eigenequation are

$$\hat{\mathcal{N}}_g \equiv \hat{\mathcal{A}}_{+}\hat{\mathcal{A}}_{-} \quad ; \quad \hat{\mathcal{N}}_g | n >= {}_p e_q(n) | n > \tag{4.1}$$

Consequently, the generalized Mandel parameter is defined as

$$\boldsymbol{Q}_{M,g} = \frac{\left(\Delta \hat{\mathcal{N}}_g\right)^2_{\mathcal{Z}} - <\hat{\mathcal{N}}_g>_{\mathcal{Z}}}{<\hat{\mathcal{N}}_g>_{\mathcal{Z}}} = \frac{<\hat{\mathcal{N}}_g^{\,2}>_{\mathcal{Z}} - \left(<\hat{\mathcal{N}}_g>_{\mathcal{Z}}\right)^2}{<\hat{\mathcal{N}}_g>_{\mathcal{Z}}} - 1 \tag{4.2}$$

Taking into account the mathematical expectation

$$<\hat{\mathcal{N}}_g^{\,s}>_{\mathcal{Z}} = \frac{1}{{}_p\mathcal{F}_q\left(|\mathcal{Z}|^2\right)} \sum_{n=0}^{d-1} \frac{\left(|\mathcal{Z}|^2\right)^n}{{}_p\rho_q(n)} \left[{}_p e_q(n)\right]^s \tag{4.3}$$

the generalized Mandel parameter becomes

$$\boldsymbol{Q}_{M,g} = \frac{\sum_{n=0}^{d-1} \frac{\left(|\mathcal{Z}|^2\right)^n}{{}_p\rho_q(n)} \left[{}_p e_q(n)\right]^2}{\sum_{n=0}^{d-1} \frac{\left(|\mathcal{Z}|^2\right)^n}{{}_p\rho_q(n)} \left[{}_p e_q(n)\right]} - \frac{\sum_{n=0}^{d-1} \frac{\left(|\mathcal{Z}|^2\right)^n}{{}_p\rho_q(n)} \left[{}_p e_q(n)\right]}{\sum_{n=0}^{d-1} \frac{\left(|\mathcal{Z}|^2\right)^n}{{}_p\rho_q(n)}} - 1 \tag{4.4}$$

Since the coefficients $g_s(n) \equiv \frac{\left[{}_p e_q(n)\right]^s}{{}_p\rho_q(n)}$ are strictly positive, for large values of $|\mathcal{Z}|^2$, we will use the forced factor method, i.e. we factor out the variable raised to the highest power $\left(|\mathcal{Z}|^2\right)^{d-1}$ and we have

$$\sum_{n=0}^{d-1} g_s(n) \left(|\mathcal{Z}|^2\right)^n = \left(|\mathcal{Z}|^2\right)^{d-1} \left[ \frac{g_s(0)}{\left(|\mathcal{Z}|^2\right)^{d-1}} + \frac{g_s(1)}{\left(|\mathcal{Z}|^2\right)^{d-2}} + ... + g_s(d-1) \right] \tag{4.5}$$

Since the term with the highest power is dominant, w will have

$$\lim_{|\mathcal{Z}|^2 \to \infty} \sum_{n=0}^{d-1} g_s(n) \left(|\mathcal{Z}|^2\right)^n = g_s(d-1) \lim_{|\mathcal{Z}|^2 \to \infty} \left(|\mathcal{Z}|^2\right)^{d-1} = g_s(d-1)(+\infty) \tag{4.6}$$

Substituting these limits, for Mandel’s generalized parameter, we obtain

$$\boldsymbol{Q}_{M,g} = \lim_{|\mathcal{Z}|^2 \to \infty} \left[ \frac{g_2(d-1)\left(|\mathcal{Z}|^2\right)^{d-1}}{g_1(d-1)\left(|\mathcal{Z}|^2\right)^{d-1}} - \frac{g_1(d-1)\left(|\mathcal{Z}|^2\right)^{d-1}}{g_0(d-1)\left(|\mathcal{Z}|^2\right)^{d-1}} \right] - 1 = \frac{\frac{\left[{}_p e_q(n)\right]^2}{{}_p\rho_q(n)}}{\frac{{}_p e_q(n)}{{}_p\rho_q(n)}} - \frac{\frac{{}_p e_q(n)}{{}_p\rho_q(n)}}{\frac{1}{{}_p\rho_q(n)}} - 1 = -1 \tag{4.7}$$

This means that for large values of the parameter $|\mathcal{Z}|^2$, Mandel's generalized parameter $\boldsymbol{Q}_{M,g}$ is strictly negative, that is, the truncated coherent states obey sub-Poissonian statistics.

A more direct way to obtain the same result is by using the definition of the truncated coherent state and taking into account that the ladder operators are adjoints.

Expressed in terms of ladder operators, the generalized Mandel parameter is given by the expression

$$\boldsymbol{Q}_{M,g} = \frac{<\hat{\mathcal{A}}_+^2 \hat{\mathcal{A}}_-^2>_Z + <\hat{\mathcal{A}}_+ \left[ \hat{\mathcal{A}}_- , \hat{\mathcal{A}}_+ \right] \hat{\mathcal{A}}_->_Z - \left( <\hat{\mathcal{A}}_+ \hat{\mathcal{A}}_->_Z \right)^2}{<\hat{\mathcal{A}}_+ \hat{\mathcal{A}}_->_Z} - 1 \tag{4.8}$$

Within the formalism of the DOOT technique, the ladder operators are commutable, so the relation above comes down to

$$\boldsymbol{Q}_{M,g} = \# \frac{<\hat{\mathcal{A}}_+^2 \hat{\mathcal{A}}_-^2>_Z - \left( <\hat{\mathcal{A}}_+ \hat{\mathcal{A}}_->_Z \right)^2}{<\hat{\mathcal{A}}_+ \hat{\mathcal{A}}_->_Z} \# - 1 \tag{4.9}$$

According to the definition of truncated coherent states, we will have, successively

$$<\hat{\mathcal{A}}_+ \hat{\mathcal{A}}_->_Z = <\mathcal{Z}| \hat{\mathcal{A}}_+ \hat{\mathcal{A}}_- |\mathcal{Z}> = \left( <\mathcal{Z}| \hat{\mathcal{A}}_+ \right) \left( \hat{\mathcal{A}}_- |\mathcal{Z}> \right) = |\mathcal{Z}|^2 \tag{4.10}$$

$$<\# \hat{\mathcal{A}}_+^2 \hat{\mathcal{A}}_-^2 \#>_Z = \# \left( <\mathcal{Z}| \hat{\mathcal{A}}_+^2 \right) \left( \hat{\mathcal{A}}_-^2 |\mathcal{Z}> \right) \# = \left( \mathcal{Z}^* \right)^2 \mathcal{Z}^2 = |\mathcal{Z}|^4 \tag{4.11}$$

Therefore, the generalized Mandel parameter becomes

$$\boldsymbol{Q}_{M,g} = \frac{|\mathcal{Z}|^4 - \left( |\mathcal{Z}|^2 \right)^2}{|\mathcal{Z}|^2} - 1 = -1 \tag{4.12}$$

i.e. the behavior of the $|\mathcal{Z}>$ for large values of the parameter $|\mathcal{Z}|^2$ is strictly sub-Poissonian.

For the small values of argument, $|\mathcal{Z}|^2 <<$ , in the expansion

$$\sum_{n=0}^{d-1} g_s(n) \left( |\mathcal{Z}|^2 \right)^n = g_s(0) + g_s(1) |\mathcal{Z}|^2 + g_s(2) \left( |\mathcal{Z}|^2 \right)^2 + ... + g_s(d-1) \left( |\mathcal{Z}|^2 \right)^{d-1} \tag{4.13}$$

we have $g_s(0) = 0$, as well as

$$g_s(1) = \left. \frac{\left[ {}_p e_q(n) \right]^s}{{}_p \rho_q(n)} \right|_{n=1} = \left. \left[ n \frac{\prod_{j=1}^{q} (b_j - 1 + n)}{\prod_{i=1}^{p} (a_i - 1 + n)} \right]^s \frac{\prod_{i=1}^{p} (a_i)_n}{n! \prod_{j=1}^{q} (b_j)_n} \right|_{n=1} = \left[ \frac{\prod_{j=1}^{q} b_j}{\prod_{i=1}^{p} a_i} \right]^s \frac{\prod_{i=1}^{p} a_i}{\prod_{j=1}^{q} b_j} \tag{4.14}$$

$$g_1(1) = 1 \ , \ g_2(1) = \frac{\prod_{j=1}^{q} b_j}{\prod_{i=1}^{p} a_i} \tag{4.15}$$

Since the dominant term is $|\mathcal{Z}|^2$; that is, the sum can be approximated as follows

$$\sum_{n=0}^{d-1} g_s(n) \left( |\mathcal{Z}|^2 \right)^n \approx g_s(1) |\mathcal{Z}|^2 \tag{4.16}$$

The generalized Mandel parameter then becomes

$$\boldsymbol{Q}_{M,g} = \lim_{|\mathcal{Z}|^2 \to 0} \left[ \frac{g_2(1) |\mathcal{Z}|^2}{g_1(1) |\mathcal{Z}|^2} - \frac{g_1(1) |\mathcal{Z}|^2}{1 + |\mathcal{Z}|^2} \right] - 1 = \lim_{|\mathcal{Z}|^2 \to 0} \left[ \frac{\prod_{j=1}^{q} b_j}{\prod_{i=1}^{p} a_i} - \frac{|\mathcal{Z}|^2}{1 + |\mathcal{Z}|^2} \right] - 1 = \frac{\prod_{j=1}^{q} b_j}{\prod_{i=1}^{p} a_i} - 1 \tag{4.17}$$

Indeed, for small $|\mathcal{Z}|^2$, the sign of the generalized Mandel parameter for the truncated coherent states under examination depends on the value of the ratio between $\prod_{j=1}^{q} b_j$ and $\prod_{i=1}^{p} a_i$.

Therefore, the result can be $<0$, $=0$, or $>0$.

This method leads to additional conclusions regarding the behavior of truncated generalized coherent states.

## 5. Mixed states

It is well known that the description of a mixed state of a quantum system cannot be achieved using state functions; instead, the density operator $\hat{\rho}$ must be employed.

$$\hat{\rho} = \sum_{n=0}^{d-1} \rho_n \, |n><n| = \sum_{n=0}^{d-1} \rho_n \, \mathcal{u}_n \tag{5.1}$$

where $\rho_n$ is the probability with which the pure state $|n>$ enters the mixture, $\mathcal{u}_n$ being the density operator (the Fock projector) corresponding to this pure state.

For a quantum system with $d$ energy levels, in thermodynamic equilibrium with its environment, that is, governed by the canonical distribution, the density operator is expressed as

$$\hat{\rho} = \frac{1}{Z(\beta)} \sum_{n=0}^{d-1} e^{-\beta E_n} \, |n><n| = \sum_{n=0}^{d-1} \frac{e^{-\beta E_n}}{Z(\beta)} \mathcal{u}_n = \begin{pmatrix} \frac{1}{Z(\beta)} e^{-\beta E_0} & 0 & \ddots & 0 \\ 0 & \frac{1}{Z(\beta)} e^{-\beta E_1} & \ddots & \ddots \\ \ddots & \ddots & \ddots & 0 \\ 0 & 0 & \ddots & \frac{1}{Z(\beta)} e^{-\beta E_{d-1}} \end{pmatrix} \tag{5.2}$$

where $\beta = (k_B T)^{-1}$ is the parameter corresponding to the equilibrium temperature $T$, and $k_B$ is Boltzmann's constant. The partition function $Z(\beta)$ is calculated as $Z(\beta) = \mathrm{Tr}\, \rho = \sum_{n=0}^{d-1} e^{-\beta E_n}$ and this ensuring that the density operator is normalized to unity.

In an arbitrary representation of the density operator, the diagonal elements of the density operator, that is, the diagonal elements of the density matrix in that representation, are referred to as the Husimi distribution function $Q\left(|\mathcal{Z}|^2\right)$ [21], [22].

In the representation of truncated coherent states $|\mathcal{Z}>$ this has the following expression

$$\begin{aligned} Q\left(|\mathcal{Z}|^2\right) &\equiv <\mathcal{Z}|\hat{\rho}|\mathcal{Z}> = \frac{1}{Z(\beta)} \sum_{n=0}^{d-1} e^{-\beta E_n} \, |<\mathcal{Z}|n>|^2 = \frac{1}{Z(\beta)} \frac{1}{{}_p\mathcal{F}_q\left(|\mathcal{Z}|^2\right)} \sum_{n=0}^{d-1} e^{-\beta E_n} \frac{\left(|\mathcal{Z}|^2\right)^n}{{}_p\rho_q(n)} = \\ &= \frac{1}{Z(\beta)} \frac{1}{{}_p\mathcal{F}_q\left(|\mathcal{Z}|^2\right)} \sum_{n=0}^{d-1} e^{-\beta E_n} \frac{\sum_{k=0}^{d-1} \left(|z_k|^2\right)^n \mathcal{u}_k}{{}_p\rho_q(n)} = \sum_{k=0}^{d-1} \left[\mathcal{P}_k^{(p\,q)}\right]^2 \left[ \frac{1}{Z(\beta)} \sum_{n=0}^{d-1} e^{-\beta E_n} \frac{1}{{}_p\mathcal{F}_q\left(|z_k|^2\right)} \frac{\left(|z_k|^2\right)^n}{{}_p\rho_q(n)} \right] \mathcal{u}_k \end{aligned} \tag{5.3}$$

Since the quantity in the square brackets represents just the Husimi distribution function for a single variable $z_k$, we finally obtain that the Husimi distribution function for the global variable $\mathcal{Z}$ is

$$< \mathcal{Z} | \hat{\rho} | \mathcal{Z} > = \sum_{k=0}^{d-1} \left[ \mathcal{P}_k^{(p\,q)} \right]^2 < z_k | \hat{\rho} | z_k > \mathcal{u}_k \quad , \quad Q\left( | \mathcal{Z} |^2 \right) = \sum_{k=0}^{d-1} \left[ \mathcal{P}_k^{(p\,q)} \right]^2 Q\left( | z_k |^2 \right) \mathcal{u}_k \tag{5.4}$$

Moreover, the density operator can also be represented in an integral manner and tis relation is known as the diagonal representation of the density operator. Let us determine the diagonal representation of the density operator in the global truncated coherent-state representation $| \mathcal{Z} >$, that is, the decomposition of the density operator in terms of the projectors $| \mathcal{Z} >< \mathcal{Z} |$ of the coherent states. We assume that the global integral representation (corresponding to the global variable $\mathcal{Z}$) is similar, in terms of its mathematical structure, to the integral representation of the density operator $\hat{\rho}_k$ corresponding to a single variable $z_k$. This hypothesis is a consequence of applying the general formula, Eq. (1.15). Therefore, we have

$$\hat{\rho} = \int d\mu(\mathcal{Z}) P\left( | \mathcal{Z} |^2 \right) | \mathcal{Z} >< \mathcal{Z} | = \sum_{n=0}^{d-1} \frac{e^{-\beta E_n}}{Z(\beta)} \mathcal{u}_n \tag{5.5}$$

where $P\left( | \mathcal{Z} |^2 \right)$ is the so called *P*-quasi distribution function. In the integral representation of the density operator, this quasi-distribution plays the role of the weighting function for the projectors $| \mathcal{Z} >< \mathcal{Z} |$ in terms of which the decomposition was performed.

Let us determine the expression for this global *P*-quasi-distribution function $P\left( | \mathcal{Z} |^2 \right)$ expressed in terms of individual variables $z_k$. According Eq. (1.15), this will be

$$P\left( | \mathcal{Z} |^2 \right) = \sum_{n=0}^{d-1} P_n\left( | z_s |^2 \right) \mathcal{u}_n \tag{5.6}$$

We will substitute all the entities known so far into the relationship above.

For the sake of simplicity, we will use the abbreviated notation for Meijer G-function

$$G_{p,\,q+1}^{q+1,0}\left( | z_k |^2 \,|... \right) \equiv G_{p,\,q+1}^{q+1,0}\left( | z_k |^2 \left| \begin{matrix} / \; ; & \{a_i - 1\}_1^p \\ 0 , \{b_j - 1\}_1^q \; ; & / \end{matrix} \right. \right) \tag{5.7}$$

The integration measure for the individual variable was deduced in the previous section

$$d\mu(z_k) = \Gamma(\boldsymbol{a} / \boldsymbol{b}) \frac{d\varphi_k}{2\pi} d\left( | z_k |^2 \right) G_{p,\,q+1}^{q+1,0}\left( | z_k |^2 \left| \begin{matrix} / \; ; & \{a_i - 1\}_1^p \\ 0 , \{b_j - 1\}_1^q \; ; & / \end{matrix} \right. \right) {}_p\mathcal{F}_q\left( | z_k |^2 \right) \tag{5.8}$$

After performing the angular integration, regarding the $z_k$ variables, we will have

$$\begin{aligned} \hat{\rho} &= \int \sum_{k=0}^{d-1} d\mu(z_k) \mathcal{u}_k \sum_{n=0}^{d-1} P_n\left( | z_k |^2 \right) \mathcal{u}_n \frac{1}{{}_p\mathcal{F}_q\left( | z_k |^2 \right)} \sum_{s=0}^{d-1} \frac{1}{{}_p\rho_q(s)} \left( \sum_{k=o}^{d-1} \left( | z_k |^2 \right)^s \mathcal{u}_k \right) \mathcal{u}_n = \\ &= \sum_{n=0}^{d-1} \left[ \int_0^{\infty} d\left( | z_k |^2 \right) G_{p,\,q+1}^{q+1,0}\left( | z_k |^2 \,|... \right) P_k\left( | z_k |^2 \right) \frac{\left( | z_k |^2 \right)^n}{{}_p\rho_q(n)} \right] \mathcal{u}_n = \sum_{n=0}^{d-1} \frac{e^{-\beta E_n}}{Z(\beta)} \mathcal{u}_n \end{aligned} \tag{5.9}$$

The integral within the square brackets is, once again, an integral of the Stieltjes-moment type, involving the unknown function $\tilde{P}_n\left( | z_k |^2 \right) \equiv G_{p,\,q+1}^{q+1,0}\left( | z_k |^2 \,|... \right) P_n\left( | z_k |^2 \right)$. The equality of the two expressions for the global density operator $\hat{\rho}$ is obtained if we have

$$\int_0^\infty d\left(|z_k|^2\right)\tilde{P}_n\left(|z_k|^2\right)\left(|z_k|^2\right)^n = \frac{e^{-\beta E_n}}{Z(\beta)}\, {}_p\rho_q(n) \tag{5.10}$$

Let us recall that ${}_p\rho_q(n)$ can be expressed in terms of Euler’s gamma functions, such that the moment problem becomes solvable. However, it is solvable only in a few cases where the dependence on $E_n = f(n)$ is linear or quadratic. In these solvable cases, the solution is proportional to Meijer's G-function.

Just like the expression for coherent states, the *P*-function does not have the same expression for all coherent states; it must be determined for each quantum system under study.

Consequently, the integral representation of the global density operator, expressed in terms of the integral representations of density operators depending on a single variable is

$$\hat{\rho} = \sum_{n=0}^{d-1}\hat{\rho}_n \boldsymbol{u}_n = \sum_{n=0}^{d-1}\left[\int d\mu(z_k)\tilde{P}_n\left(|z_k|^2\right)|z_k><z_k|\right]\boldsymbol{u}_n = \sum_{n=0}^{d-1}\frac{e^{-\beta E_n}}{Z(\beta)}\boldsymbol{u}_n \tag{5.11}$$

We will seek its expression by starting from the derivation of the *P*-function for single-variable coherent states, for which the associated density operator is given by the expression

$$\hat{\rho}_n = \int d\mu(z_k)\tilde{P}_n\left(|z_k|^2\right)|z_k><z_k| \tag{5.12}$$

Substituting, after performing the angular integral, the integral must be equal to

$$\int_0^\infty d\left(|z_k|^2\right) G_{p,\,q+1}^{q+1,0}\left(|z_k|^2 \left|\begin{matrix} /\,; & \{a_i-1\}_1^p \\ 0,\{b_j-1\}_1^q\,; & / \end{matrix}\right.\right)\tilde{P}_n\left(|z_k|^2\right)\left(|z_k|^2\right)^n = \frac{1}{Z(\beta)}\frac{1}{\Gamma(\boldsymbol{\mathcal{a}}/\boldsymbol{\mathcal{b}})}e^{-\beta E_n}\ {}_p\rho_q(n) \tag{5.13}$$

As we have stated above, determining the function $P_n\left(|z_k|^2\right)$ cannot be done without knowing how the energy eigenvalues depend on the principal quantum number. In the general case, the energy eigenvalues of a quantum system can be written in the form $E_n = \hbar\omega\, e(n)$, where $e(n)$ are the dimensionless eigenvalues. For most quantum systems, this dependence is nonlinear, which leads to certain difficulties in finding a solution. Even in such cases, the solution is relatively difficult to obtain, and can be derived exactly only for a few quantum systems, specifically those where this dependence is linear or quadratic (for instance, the Morse oscillator; in that case, a specific "ansatz" must be applied (see [23]).

From the structure of the equation above, it can be observed that, in the general case, Meijer's G-function must contain, within its argument, a factor that depends on the equilibrium temperature (through the parameter $\beta$ ), as well as on the elementary quanta $\hbar\omega$ therefore, it must take the form $G_{p,\,q+1}^{q+1,0}\left(f(\beta)|z_k|^2 \left|\, ...\right.\right)$ .

Consequently, the *P*-quasi-distribution function for a single variable $z_k$ is

$$P_n\left(|z_k|^2\right) = C(\beta)\frac{G_{p,\,q+1}^{q+1,0}\left(f(\beta)|z_k|^2 \left|\begin{matrix} /\,; & \{a_i-1\}_1^p \\ 0\,,\{b_j-1\}_1^q\,; & / \end{matrix}\right.\right)}{G_{p,\,q+1}^{q+1,0}\left(|z_k|^2 \left|\begin{matrix} /\,; & \{a_i-1\}_1^p \\ 0\,,\{b_j-1\}_1^q\,; & / \end{matrix}\right.\right)} \equiv C(\beta)\frac{G_{p,\,q+1}^{q+1,0}\left(f(\beta)|z_k|^2 \left|...\right.\right)}{G_{p,\,q+1}^{q+1,0}\left(|z_k|^2 \left|...\right.\right)} \tag{5.14}$$

where $C(\beta)$ and $f(\beta)$ are some known functions depending on variable $\beta$ .

In these formulas, by particularizing the energy eigenvalues expression $E_n$, the final *P*-quasi distribution function can be found. For example, for a quantum system with linear spectrum $E_n = \hbar\omega n + E_0$, the final expression is

$$P_n\left(|z|^2\right) = \left(e^{\beta\hbar\omega} - 1\right) \frac{G_{p,\,q+1}^{q+1,0}\left( e^{\beta\hbar\omega} |z_k|^2 \left| \begin{matrix} / \,; & \{a_i - 1\}_1^p \\ 0, \{b_j - 1\}_1^q \,; & / \end{matrix} \right. \right)}{G_{p,\,q+1}^{q+1,0}\left( |z_k|^2 \left| \begin{matrix} / \,; & \{a_i - 1\}_1^p \\ 0, \{b_j - 1\}_1^q \,; & / \end{matrix} \right. \right)} \equiv \left(e^{\beta\hbar\omega} - 1\right) \frac{G_{p,\,q+1}^{q+1,0}\left( e^{\beta\hbar\omega} |z_k|^2 \,|\, ... \right)}{G_{p,\,q+1}^{q+1,0}\left( |z_k|^2 \,|\, ... \right)} \tag{5.15}$$

The global *P*-quasi distribution function $P\left(|\mathcal{Z}|^2\right)$, depending on the variable $|\mathcal{Z}|^2$, will be, therefore

$$P\left(|\mathcal{Z}|^2\right) = \left(e^{\beta\hbar\omega} - 1\right) \sum_{k=0}^{d-1} \frac{G_{p,\,q+1}^{q+1,0}\left( e^{\beta\hbar\omega} |z_k|^2 \,|\, ... \right)}{G_{p,\,q+1}^{q+1,0}\left( |z_k|^2 \,|\, ... \right)} \mathcal{u}_k \tag{5.16}$$

Using Eq. (1.15), in the end we will get

$$P\left(|\mathcal{Z}|^2\right) = \left(e^{\beta\hbar\omega} - 1\right) \frac{G_{p,\,q+1}^{q+1,0}\left( e^{\beta\hbar\omega} |\mathcal{Z}|^2 \left| \begin{matrix} / \,; & \{a_i - 1\}_1^p \\ 0, \{b_j - 1\}_1^q \,; & / \end{matrix} \right. \right)}{G_{p,\,q+1}^{q+1,0}\left( |\mathcal{Z}|^2 \left| \begin{matrix} / \,; & \{a_i - 1\}_1^p \\ 0, \{b_j - 1\}_1^q \,; & / \end{matrix} \right. \right)} \tag{5.17}$$

Returning to the expression of the diagonal representation of the density operator in terms of the global variable $\mathcal{Z}$, after performing the calculations, we will see that Eq. (5.5) is satisfied with this result.

On the other hand, it can be easily demonstrated that *P*-quasi distribution functions are normalized to unity, a general requirement imposed on all distribution functions.

## 6. Systems of identical particles

Let us consider a system composed of identical particles, for example, bosons. From a mathematical standpoint, the description of this system is equivalent to the description of a system of one-dimensional harmonic oscillators. However, we shall now consider the oscillators to be anharmonic—that is, generalized—and associate with them a pair of ladder operators, the creation $\hat{\boldsymbol{\mathcal{A}}}_k^+ = {}_p f_q\left(\hat{\boldsymbol{\mathcal{N}}}_k\right) \hat{\boldsymbol{a}}_k^+$ and the annihilation $\hat{\boldsymbol{\mathcal{A}}}_k^- = \hat{\boldsymbol{a}}_k \, {}_p f_q\left(\hat{\boldsymbol{\mathcal{N}}}_k\right)$.

We consider the system under examination to be a system with $d-1$ energy levels. The global state of the system is described by a multidimensional vector, resulting from the cartesian product of the individual vectors associated with each individual particle.

$$|n_0, n_1, ..., n_k, ..., n_{d-1}> = |n_0> \otimes |n_1> ... \otimes |n_k> \otimes ... \otimes |n_{d-1}> = \prod_{k=0}^{d-1} \otimes |n_k> \tag{6.1}$$

where $n_k$ is the number of bosons in the quantum state $|n_k>$.

These vectors form an orthonormal basis in the multi-dimensional Fock space.

The action of ladder operators on global state vectors is

$$\hat{\mathcal{A}}_k^- | n_0, n_1, ..., n_k, ..., n_{d-1} >= \sqrt{e(n_k)} | n_0, n_1, ..., n_k - 1, ..., n_{d-1} > \tag{6.2}$$

$$\hat{\mathcal{A}}_k^+ | n_0, n_1, ..., n_k, ..., n_{d-1} >= \sqrt{e(n_k + 1)} | n_0, n_1, ..., n_k + 1, ..., n_{d-1} > \tag{6.3}$$

$$\hat{\mathcal{A}}_k^+ \hat{\mathcal{A}}_k^- | n_0, n_1, ..., n_k, ..., n_{d-1} >= e(n_k) | n_0, n_1, ..., n_k, ..., n_{d-1} > \tag{6.4}$$

Let us introduce the global ladder operators, defined as the product of the corresponding individual operators:

$$\hat{\mathcal{A}}_- \equiv \prod_{k=0}^{d-1} \hat{\mathcal{A}}_k^- \quad , \quad \hat{\mathcal{A}}_+ \equiv \prod_{k=0}^{d-1} \hat{\mathcal{A}}_k^+ \tag{6.5}$$

and let us see what the expression is for truncated generalised coherent states for this bosonic many-particle system with $d-1$ energy levels.

We assume that the global state of the system of non-interacting bosons is a coherent state $| \mathcal{Z} >$ defined in the Barut-Girardello manner, as usual.

$$\hat{\mathcal{A}}_- | \mathcal{Z} >= \mathcal{Z} | \mathcal{Z} > \tag{6.6}$$

To determine the explicit expression for the global coherent state $| \mathcal{Z} >$, we will expand it in terms of the global Fock vectors od the system.

$$\begin{aligned}
| \mathcal{Z} >= \sum_{\{n_k\}} C_{\{n_k\}} \left( | \mathcal{Z} |^2 \right) | n_0, n_1, ..., n_k, ..., n_{d-1} >= \sum_{\{n_k\}} C_{\{n_k\}} \left( | \mathcal{Z} |^2 \right) \prod_{k=0}^{d-1} \otimes | n_k >= \\
= \prod_{k=0}^{d-1} \otimes \left[ \sum_{\{n_k\}} C_{\{n_k\}} \left( | \mathcal{Z} |^2 \right) | n_k > \right] , \\
\{n_k\} \equiv n_0, n_1, ..., n_k, ..., n_{d-1} \ , \quad n_k = 0, 1, ..., d-1
\end{aligned} \tag{6.7}$$

By applying the annihilation operator, we obtain

$$\begin{aligned}
\hat{\mathcal{A}}_- | \mathcal{Z} >= \prod_{k=0}^{d-1} \hat{\mathcal{A}}_k^- | \mathcal{Z} >= \prod_{k=0}^{d-1} \otimes \left[ \sum_{\{n_k\}} C_{\{n_k\}} \left( | \mathcal{Z} |^2 \right) \hat{\mathcal{A}}_k^- | n_k > \right] = \\
= \prod_{k=0}^{d-1} \otimes \left[ \sum_{\{n_k\}} C_{\{n_k\}} \left( | \mathcal{Z} |^2 \right) \sqrt{e(n_k)} | n_k - 1 > \right]
\end{aligned} \tag{6.8}$$

Since, in the absence of interactions, the individual modes are completely independent and decoupled, it follows that the global coefficient $C_{\{n_k\}} \left( | \mathcal{Z} |^2 \right)$ can be expressed as a product of coefficients pertaining to the individual modes, each depending on a single complex variable:

$$C_{\{n_k\}} \left( | \mathcal{Z} |^2 \right) \equiv C_{n_0} \left( | z_k |^2 \right) C_{n_1} \left( | z_k |^2 \right) ... C_{n_{d-1}} \left( | z_k |^2 \right) = \prod_{k=0}^{d-1} C_{n_k} \left( | z_k |^2 \right) \tag{6.9}$$

Consequently, the global truncated coherent states is

$$| \mathcal{Z} >= \prod_{k=0}^{d-1} \otimes | z_k >= \prod_{k=0}^{d-1} \otimes \left[ \sum_{\{n_k\}} C_{n_k} \left( | z_k |^2 \right) | n_k > \right] \tag{6.10}$$

and the above relation becomes

$$\begin{aligned} \hat{\mathcal{A}}_{-} \,|\, \mathcal{Z} > = \prod_{k=0}^{d-1} \hat{\mathcal{A}}_k^{-} \,|\, \mathcal{Z} > = \prod_{k=0}^{d-1} \otimes \left[ \sum_{\{n_k\}} C_{n_k}\left(| z_k |^2\right) \hat{\mathcal{A}}_k^{-} \,|\, n_k > \right] = \\ = \prod_{k=0}^{d-1} \otimes \left[ \sum_{\{n_k\}} C_{n_k}\left(| z_k |^2\right) \sqrt{e(n_k)} \,|\, n_k - 1 > \right] \end{aligned} \tag{6.11}$$

On the other hand, the right-hand side of the global truncated coherent states definition is

$$\mathcal{Z} \,|\, \mathcal{Z} > = = \left( \sum_{j=0}^{d-1} z_j \,\mathcal{u}_j \right) \prod_{k=0}^{d-1} \otimes \left[ \sum_{\{n_k\}} C_{n_k}\left(| z_k |^2\right) | n_k > \right] = \prod_{k=0}^{d-1} \otimes \left[ \sum_{\{n_k\}} z_k \mathcal{u}_k C_{n_k}\left(| z_k |^2\right) | n_k > \right] \tag{6.12}$$

Equating the two expressions above, we get

$$\sum_{\{n_k\}} C_{n_k}\left(| z_k |^2\right) \sqrt{e(n_k)} \,|\, n_k - 1 > = \sum_{\{n_k\}} z_k \mathcal{u}_k C_{n_k}\left(| z_k |^2\right) | n_k > \tag{6.13}$$

Multiplying by $< m_k |$ we get

$$C_{m_k+1}\left(| z_k |^2\right) = C_{m_k}\left(| z_k |^2\right) \frac{z_k \mathcal{u}_k}{\sqrt{e(m_k+1)}} \quad , \quad k = 0, 1, ..., d-1 \tag{6.14}$$

The recursion method leads us to the final expression $\left( m_k = 0, 1, ..., n_k \right)$

$$C_{n_k}\left(| z_k |^2\right) = C_0\left(| z_k |^2\right) \frac{\left(z_k \mathcal{u}_k\right)^{n_k}}{\sqrt{e(1)e(2)...e(n_k)}} = C_0\left(| z_k |^2\right) \frac{\left(z_k \mathcal{u}_k\right)^{n_k}}{\sqrt{{}_p\rho_q(n_k)}} \tag{6.15}$$

which is precisely the coefficient in the development of coherent states of the variable $z_k \mathcal{u}_k$, i.e. the result of the definition $\hat{\mathcal{A}}_k^{-} \,|\, z_k \mathcal{u}_k > = z_k \mathcal{u}_k \,|\, z_k \mathcal{u}_k >$:

$$| z_k \mathcal{u}_k > = C_0 \sum_{n_k=0}^{d-1} \frac{\left(z_k \mathcal{u}_k\right)^{n_k}}{\sqrt{{}_p\rho_q(n_k)}} | n_k > = \left[ C_0 \sum_{n_k=0}^{d-1} \frac{\left(z_k \mathcal{u}_k\right)^{n_k}}{\sqrt{{}_p\rho_q(n_k)}} | n_k > \right] \mathcal{u}_k = | z_k > \mathcal{u}_k \tag{6.16}$$

The expression of the normalized function $C_{n_0} = C_{n_0}\left(| z_k |^2\right)$ is obtained from the condition $< z_k \mathcal{u}_k \,|\, z_k \mathcal{u}_k > = 1$ whence it follows that

$$\left[ C_{n_0} \right]^{-2} = {}_p\mathcal{F}_q\left( \{a_i\}_{i=1}^{p} ; \{b_j\}_{j=1}^{q} ; | z_k |^2 \right) \equiv {}_p\mathcal{F}_q\left(| z_k |^2\right) \tag{6.17}$$

This function is evidently a truncated hypergeometric function, that is, a hypergeometric polynomial of degree $d-1$. Consequently, the coherent states for the variable $z_k$ are

$$| z_k \mathcal{u}_k > = \frac{1}{\sqrt{{}_p\mathcal{F}_q\left(| z_k |^2\right)}} \sum_{n_k=0}^{d-1} \frac{\left(z_k \mathcal{u}_k\right)^{n_k}}{\sqrt{{}_p\rho_q(n_k)}} | n_k > \tag{6.18}$$

Finally, the global truncated coherent states becomes

$$| \mathcal{Z} > = \prod_{k=0}^{d-1} \otimes | z_k \mathcal{u}_k > \tag{6.19}$$

This means that a global truncated coherent state of a whole system of independent, non-interacting bosons in the Fock space, with $d$ energy levels or modes, can be expressed as a product of individual coherent states associated with each individual mode.

This relation can also be obtained if we define coherent states in the Klauder-Perelomov manner.

$$|\mathcal{Z}>_{KP}=\frac{1}{\sqrt{N\left(|\mathcal{Z}|^2\right)}}\#\exp\left(\mathcal{Z}\hat{\mathcal{A}}_+-\mathcal{Z}^*\hat{\mathcal{A}}_-\right)\#\underbrace{|00...0>}_{d\text{ times}}=\frac{1}{\sqrt{N\left(|\mathcal{Z}|^2\right)}}\exp\left(\mathcal{Z}\hat{\mathcal{A}}_+\right)\underbrace{|00...0>}_{d\text{ times}} \tag{6.20}$$

where we use the DOOT rules (i.e. the rule that the operators $\hat{\mathcal{A}}_+$ and $\hat{\mathcal{A}}_-$ are commutable), as well as the Baker-Campbel-Hausdorff (BCH) formula. The global vacuum state is

$$\underbrace{|00...0>}_{d\text{ times}}=\underbrace{|0>\otimes\, 0>\otimes...\otimes|0>}_{d\text{ times}}=\prod_{j=0}^{d-1}\otimes|0> \tag{6.21}$$

$$\begin{aligned}|\mathcal{Z}>_{KP}&=\frac{1}{\sqrt{N\left(|\mathcal{Z}|^2\right)}}\exp\left[\sum_{j=0}^{d-1}z_j\mathcal{u}_j\prod_{k=0}^{d-1}\hat{\mathcal{A}}_k^+\right]\prod_{k=0}^{d-1}\otimes|0>=\\&=\frac{1}{\sqrt{N\left(|\mathcal{Z}|^2\right)}}\sum_{\{n_k\}=0}^{d-1}\frac{\left(\sum_{j=0}^{d-1}z_j\mathcal{u}_j\right)^{n_k}}{(n_k)!}\prod_{k=0}^{d-1}\left(\hat{\mathcal{A}}_k^+\right)^{n_k}\prod_{k=0}^{d-1}\otimes|0>\end{aligned} \tag{6.22}$$

$$\prod_{k=0}^{d-1}\left(\hat{\mathcal{A}}_k^+\right)^{n_k}\prod_{k=0}^{d-1}\otimes|0>=\prod_{k=0}^{d-1}\otimes\left(\hat{\mathcal{A}}_k^+\right)^{n_k}|0>=\prod_{k=0}^{d-1}\otimes\sqrt{{}_p\rho_q(n_k)}|n_k> \tag{6.23}$$

$$|\mathcal{Z}>_{KP}=\frac{1}{\sqrt{N\left(|\mathcal{Z}|^2\right)}}\prod_{k=0}^{d-1}\otimes\left[\sum_{\{n_k\}=0}^{\infty}\frac{(z_k\mathcal{u}_k)^{n_k}}{\sqrt{{}_q\rho_p(n_k)}}|n_k>\right] \tag{6.24}$$

where

$$\sum_{j=0}^{d-1}(z_j\mathcal{u}_j)^{n_k}|n_k>=\sum_{j=0}^{d-1}z_j^{n_k}|j><j|n_k>=\sum_{j=0}^{d-1}z_j^{n_k}|j>\delta_{jn_k}=z_k^{n_k}\mathcal{u}_k|n_k> \tag{6.25}$$

$${}_q\rho_p(n_k)=\frac{(n_k!)^2}{{}_p\rho_q(n_k)} \tag{6.26}$$

From the normalization condition ${}_{KP}<\mathcal{Z}|\mathcal{Z}>_{KP}=1$, we obtain the value of the normalization function $N\left(|\mathcal{Z}|^2\right)$.

$$N\left(|\mathcal{Z}|^2\right)={}_q\mathcal{F}_p\left(\{b_j\}_{j=1}^{q};\{a_i\}_{i=1}^{p};|z_k\mathcal{u}_k|^2\right)={}_q\mathcal{F}_p\left(|z_k\mathcal{u}_k|^2\right) \tag{6.27}$$

so that finally we have

$$|\mathcal{Z}>_{KP}=\prod_{k=0}^{d-1}\otimes\left[\frac{1}{\sqrt{{}_q\mathcal{F}_p\left(|z_k\mathcal{u}_k|^2\right)}}\sum_{n=0}^{\infty}\frac{(z_k\mathcal{u}_k)^n}{\sqrt{{}_q\rho_p(n)}}|n_k>\right]=\prod_{k=0}^{d-1}\otimes|z_k\mathcal{u}_k> \tag{6.28}$$

## 7. Application in Quantum Computing

In this section, we will examine some fundamental aspects regarding the application of diagonal matrices within the context of quantum computing. Quantum information is stored in a basic element of quantum computing known as a qubit (quantum bit). Unlike a classical bit, which can exist only in states 0 or 1, a qubit can exist in both states simultaneously. An intuitive physical analogy is the tossing of a coin: while in motion, it exists in a combination of both states (heads and tails), but once the coin comes to rest, it will exhibit only a single state.

A single qubit is described within a two-dimensional complex Hilbert space, $C^2$. In terms of matrices, this corresponds to a column vector of dimension $d = 2$. A qubit is an entity belonging to this $d = 2$ dimensional space, representing a logical superposition of two basis states, $|0>$ and $|1>$. Following the approach used in the preceding sections, employing complex matrices, a qubit can be expressed as follows [24]:

$$|\Psi> = z_0 |0> + z_1 |1> = z_0 \begin{pmatrix} 1 \\ 0 \end{pmatrix} + z_1 \begin{pmatrix} 0 \\ 1 \end{pmatrix} = \begin{pmatrix} z_0 \\ z_1 \end{pmatrix} \tag{7.1}$$

that is, it is determined by two complex numbers $z_0$ and $z_1$, where the normalization condition imposes the relation $|z_0|^2 + |z_1|^2 = 1$.

Thus, unlike a classical bit, which can only take the values 0 and 1, a qubit can take an infinite number of possible combinations, corresponding to the values of complex numbers $z_0$ and $z_1$ to which corresponds a point located on the Bloch sphere. This means that the information contained in a qubit is infinitely more complex than that of a classical bit. However, when the state of a qubit is measured, the result will be either $|0>$ or $|1>$, just as in the case of a classical bit. The advantage of using a qubit lies in its internal processing capacity, which is infinitely richer than that of a classical bit. This enables quantum computers to perform complex, simultaneous operations by leveraging the phenomena of interference and entanglement.

The transmission of quantum information is carried out via quantum messages, using quantum communication channels (for example, optical fiber or wireless, via satellite). A quantum message is formed through the superposition and interaction of multiple qubits, resulting from the tensor product of several qubits (multiple-qubits or qudits). A multiple-qubit system is a collection of multiple individual qubits that is treated as a single, unified system.

Without going into the details regarding the characteristics that a quantum message must possess, let us state that it is composed of a series of tensor products of many qubits. This is referred to as a multiple-qubit state and is defined as the tensor product of the individual Hilbert spaces of each qubit, with the total space being $\mathcal{H} = \underbrace{C^2 \otimes C^2 \otimes ... \otimes C^2}_{n \text{ times}}$ , $\dim \mathcal{H} = 2^n$

The basis vectors of this Hilbert space of dimension $d = 2^n$—numbering $d = 2^n$ in total and representing multiple-qubit states—are formed by all possible combinations of the initial single-qubit states $|0>$ and $|1>$; they are column vectors of the form

$$|k_1 k_2 ... k_d> = \begin{pmatrix} k_1 \\ k_2 \\ \vdots \\ k_d \end{pmatrix} \quad , \quad k_1, k_2, ..., k_d = 0, \ 1 \tag{7.2}$$

These are obtained by calculating the tensor (Kronecker) product of the individual qubits. For example, for 2 qubits, we will have $2^2 = 4$ basis vectors $|00>, |01>, |10>, |11>$, where:

$$|00>=|0>\otimes|0>=\begin{pmatrix}1\\0\end{pmatrix}\otimes\begin{pmatrix}1\\0\end{pmatrix}=\begin{pmatrix}1\\0\\0\\0\end{pmatrix}\quad,\ ...\ ,\quad |11>=|1>\otimes|1>=\begin{pmatrix}0\\1\end{pmatrix}\otimes\begin{pmatrix}0\\1\end{pmatrix}=\begin{pmatrix}0\\0\\0\\1\end{pmatrix} \tag{7.3}$$

*Note*: It should be noted that the tensor product is not commutative: $A\otimes B\neq B\otimes A$.

For a *d*-dimensional space, we will have $2^n=d$ basis vectors.

$$|\underbrace{00...0}_{d}>=\underbrace{\begin{pmatrix}1\\0\end{pmatrix}\otimes\begin{pmatrix}1\\0\end{pmatrix}...\otimes\begin{pmatrix}1\\0\end{pmatrix}}_{d}=\begin{pmatrix}1\\0\\\vdots\\0\end{pmatrix}\quad,\quad...\quad,\quad|\underbrace{11...1}_{d}>=\underbrace{\begin{pmatrix}0\\1\end{pmatrix}\otimes\begin{pmatrix}0\\1\end{pmatrix}...\otimes\begin{pmatrix}0\\1\end{pmatrix}}_{d}=\begin{pmatrix}0\\0\\\vdots\\1\end{pmatrix} \tag{7.4}$$

So, the basis vectors for a *d*-dimensional space take the form of column matrices. Consequently, a multi-qubit state can be written in the form of a column matrix. A multi-qubit state, that is, a vector in a pure state belonging to a Hilbert space of dimension $2^n=d$, is a linear combination of $n$ qubits.

$$|\Psi>=\sum_{k_0,k_1,...,k_{d-1}=0,1}c_{k_0,k_1,...,k_{d-1}}|k_0,k_1,...,k_{d-1}>=c_{10...0}\begin{pmatrix}1\\0\\\vdots\\0\end{pmatrix}+...+c_{00...1}\begin{pmatrix}0\\0\\\vdots\\1\end{pmatrix}=\begin{pmatrix}c_{10...0}\\c_{01...0}\\\vdots\\c_{00...1}\end{pmatrix} \tag{7.5}$$

So, the *n*-qubit state is a complex $2^n$ vector which is a column matrix of dimension $d\times 1$. The conjugate states is a row matrix of dimensions $1\times d$ :

$$<\Psi|=\begin{pmatrix}c_{10...0} & c_{01...0}\ ...\ c_{00...1}\end{pmatrix} \tag{7.6}$$

Consequently, the projector is a diagonal $d\times d$ matrix:

$$|\Psi><\Psi|=\begin{pmatrix}c_{10...0}\\c_{01...0}\\\vdots\\c_{00...1}\end{pmatrix}\begin{pmatrix}c_{10...0} & c_{01...0}\ ...\ c_{00...1}\end{pmatrix}=\begin{pmatrix}|c_{10...0}|^2 & 0 & \ddots & 0\\0 & |c_{01...0}|^2 & \ddots & \ddots\\\ddots & \ddots & \ddots & 0\\0 & 0 & \ddots & |c_{00...1}|^2\end{pmatrix} \tag{7.7}$$

The square of the modulus of the complex coefficients $|c_{k_1,k_2,...,k_d}|^2$ represents the probability density that the multiple-qubit system is in a pure state $|k_1,k_2,...,k_d>$. Clearly, these coefficients satisfy the relation

$$\sum_{k_0,k_1,...,k_{d-1}=0,1}|c_{k_0,k_1,...,k_{d-1}}|^2=1 \tag{7.8}$$

Recalling the expression for coherent states labeled by $\mathcal{Z}$ we can write:

$$|\mathcal{Z}>=\frac{1}{\sqrt{{}_p\mathcal{F}_q\left(|\mathcal{Z}|^2\right)}}\sum_{n=0}^{d-1}\frac{\mathcal{Z}^n}{\sqrt{{}_p\rho_q(n)}}|n>\equiv\sum_{n=0}^{d-1}C_n(\mathcal{Z})|n>=\begin{pmatrix}C_0(\mathcal{Z})\\C_1(\mathcal{Z})\\\vdots\\C_{d-1}\end{pmatrix} \tag{7.9}$$

The projector of this global coherent state is

$$|\mathcal{Z}><\mathcal{Z}|=\begin{pmatrix} C_0(\mathcal{Z}) \\ C_1(\mathcal{Z}) \\ \vdots \\ C_{d-1} \end{pmatrix}\left(C_0(\mathcal{Z}^*)\quad C_1(\mathcal{Z}^*)\ldots C_{d-1}(\mathcal{Z}^*)\right)=\begin{pmatrix} |C_0(\mathcal{Z})|^2 & 0 & \ddots & 0 \\ 0 & |C_1(\mathcal{Z})|^2 & \ddots & \ddots \\ \ddots & \ddots & \ddots & 0 \\ 0 & 0 & \ddots & |C_{d-1}(\mathcal{Z})|^2 \end{pmatrix} \quad (7.10)$$

Comparing the expressions of the projectors $|\Psi><\Psi|$ and $|\mathcal{Z}><\mathcal{Z}|$ we notice that they have the same mathematical form, and we can interpret the projector $|\mathcal{Z}><\mathcal{Z}|$, i.e. a singular diagonal matrix $d \times d$, as being a projector of a multiple-qudit system.

Therefore, on the one hand, the physical interpretation of the variable $\mathcal{Z}$ is that it represents a state vector in a *d*-dimensional Hilbert space, while on the other hand, the coherent state labeled by the complex variable $|\mathcal{Z}>$ represents a multiple-qubit in this space.

It is observed that the function $C_n(\mathcal{Z})$ has a degree of degeneracy of order $d$.

$$C_n(\mathcal{Z})=\frac{1}{\sqrt{{}_p\mathcal{F}_q\left(|\mathcal{Z}|^2\right)}}\frac{\mathcal{Z}^n}{\sqrt{{}_p\rho_q(n)}}=\frac{1}{\sqrt{{}_p\mathcal{F}_q\left(|\mathcal{Z}|^2\right)}}\frac{\sum_{k=0}^{d-1} z_k^n\, \mathcal{u}_k}{\sqrt{{}_p\rho_q(n)}}=\sum_{k=0}^{d-1}\left[\frac{1}{\sqrt{{}_p\mathcal{F}_q\left(|\mathcal{Z}|^2\right)}}\frac{z_k^n}{\sqrt{{}_p\rho_q(n)}}\right]\mathcal{u}_k \equiv$$

$$\equiv \sum_{k=0}^{d-1} c_n(z_k)\,\mathcal{u}_k = \begin{pmatrix} c_n(z_0) & 0 & \ddots & 0 \\ 0 & c_n(z_1) & \ddots & \ddots \\ \ddots & \ddots & \ddots & 0 \\ 0 & 0 & \ddots & |c_n(z_{d-1}) \end{pmatrix} \quad (7.11)$$

where $c_n(z_k)$ is the development coefficient of a sub-state $c_n(z_k)$ which depends on a single complex variable $z_k$, belonging to the global variable $\mathcal{Z}$.

Substituting into the expression of the global coherent state $|\mathcal{Z}>$, we obtain

$$|\mathcal{Z}>=\sum_{n=0}^{d-1} C_n(\mathcal{Z})|n>=\sum_{n=0}^{d-1}\begin{pmatrix} c_n(z_0) & 0 & \ddots & 0 \\ 0 & c_n(z_1) & \ddots & \ddots \\ \ddots & \ddots & \ddots & 0 \\ 0 & 0 & \ddots & c_n(z_{d-1}) \end{pmatrix}|n>=\begin{pmatrix} c_0(z_0) \\ c_1(z_1) \\ \vdots \\ c_{d-1}(z_{d-1}) \end{pmatrix} \quad (7.12)$$

From this it is observed that the global coherent state $|\mathcal{Z}>$ has the same matrix structure as the multiple-qubit expression $|\Psi>$. It follows that the global coherent state can play the role of a multiple-qubit, within a quantum computing message. But, in addition, the "coefficients" of the coherent state depending on the complex variables $z_k$, $k=0,1,\ldots,d-1$, which can take an infinity of values, it is clear that the coherent state can "carry" (transmit) much more information than the "simple" multiple-qubit $|\Psi>$.

From the above it follows a new interpretation of the global coherent state $|\mathcal{Z}>$: it is a state of a multiple-qubit quantum system, respectively, the following proportionality relationship is valid, $|\mathcal{Z}> \propto |\Psi>$. Conversely, the states of a multiple-qubit system must be coherent states.

So, a $d \times d$ diagonal matrix corresponds to a system of $n = \ln_2(d)$ qubits, respectively multiple-qubit.

When quantum information is transmitted through real physical channels, an interaction—whether thermal or magnetic in nature—always occurs between the transmitted message and the surrounding environment, affecting the initial state of the qubits. Consequently, a portion of the original quantum information is lost; this phenomenon is known as quantum decoherence. From a physical perspective, through decoherence, the initial pure state of the information transforms into a mixed state. Incidentally, decoherence can be avoided by ensuring that quantum systems operate at temperatures close to absolute zero and, naturally, under appropriate electromagnetic isolation. According to the laws of quantum mechanics, it can no longer be described by a single state vector (i.e. by a “pure qubit”), because the message transitions into a statistical mixture of classical states—that is, a mixture composed of the $n$ possible pure states, with each pure state present in the mixture with some probability $p_n$.Thus, in real-world scenarios involving the transmission of quantum information, we are not dealing with messages consisting of pure qubits; rather, due to interaction with the environment, we end up using so-called "thermal qubits." These are associated with the density operator /or density matrix. Therefore, the mixture must be described by a density operator $\hat{\rho}$ (or, in a given representation $\{X\}$, by the density matrix $< X | \hat{\rho} | X' >$):

$$\hat{\rho} = \sum_{n=0}^{d-1} p_n | \Psi_n >< \Psi_n | \tag{7.13}$$

As a result of the presence of the mixture, the corresponding density matrix will be a diagonal matrix of dimensions $d \times d$ or $2^n \times 2^n$.

$$\hat{\rho} = \sum_{n=0}^{d-1} p_n u_n = \sum_{n=0}^{d-1} \frac{e^{-\beta E_n}}{Z(\beta)} u_n = \begin{pmatrix} \frac{1}{Z(\beta)} e^{-\beta E_0} & 0 & \ddots & 0 \\ 0 & \frac{1}{Z(\beta)} e^{-\beta E_1} & \ddots & \ddots \\ \ddots & \ddots & \ddots & 0 \\ 0 & 0 & \ddots & \frac{1}{Z(\beta)} e^{-\beta E_{d-1}} \end{pmatrix} \tag{7.14}$$

The diagonal elements represent the classical probability density $p_n$ that the multiple-qubit system is in a basis state; for example, considering the $n$-th row, $| n >$ we have

$$p_n = | c_{00...1...0} |^2 = \frac{e^{-\beta E_n}}{Z(\beta)} \tag{7.15}$$

In summary, without going into detail, we can state the following:

If a quantum computer were to operate in an ideal environment (with no interactions with that environment), information could be stored (and transmitted) in the form of pure states, using state vectors $| \Psi >$.

Unfortunately, under real-world conditions, a computer interacts (thermally or magnetically) with its environment, resulting in a certain degree of decoherence, which causes pure states to transform into mixed states. This necessitates a change in the mathematical formalism employed: instead of a state vector $| \Psi >$, one must use a density operator $\hat{\rho}$ (or density matrix in some representation.

Generally, a truncated coherent state labeled by the variable $z_k$ is a column vector:

$$| z_k >= \frac{1}{\sqrt{{}_p\mathcal{F}_q\left(| z_k |^2\right)}} \sum_{n=0}^{d-1} \frac{(z_k)^n}{\sqrt{{}_p\rho_q(n)}} | n > \equiv \sum_{n=0}^{d-1} c_n(z_k) | n > \equiv \begin{pmatrix} c_0(z_k) \\ c_1(z_k) \\ \vdots \\ c_{d-1}(z_k) \end{pmatrix} \tag{7.16}$$

Next, we will examine the consequences of the proportionality relation $| \mathcal{Z} > \propto | \Psi >$ from the perspective of constructing qudit states of various dimensions $d > 2$.

Unlike the previous sections, let us now consider a multi-qudit state $| \Psi_d > \equiv | \tilde{\mathcal{Z}} >$ formed as a tensor product of $d$ coherent states $| z_k >$, each of dimension $d$.

$$| \tilde{\mathcal{Z}} >= | z_0 > \otimes | z_1 > \otimes ... \otimes | z_n > \otimes ... \otimes | z_{d-1} >= \prod_{k=0}^{d-1} \otimes | z_k >= \prod_{k=0}^{d-1} \otimes \left[ \sum_{m=0}^{d-1} c_m(z_k) | m > \right] \tag{7.17}$$

In a more compact form, this is written as

$$| \tilde{\mathcal{Z}} >= \begin{pmatrix} c_0(z_0) \\ \vdots \\ c_n(z_0) \\ \vdots \\ c_{d-1}(z_0) \end{pmatrix} \otimes ... \otimes \begin{pmatrix} c_0(z_{d-1}) \\ \vdots \\ c_n(z_{d-1}) \\ \vdots \\ c_{d-1}(z_{d-1}) \end{pmatrix} = \begin{pmatrix} c_0(z_0) c_0(z_1) ... c_0(z_{d-1}) \\ \vdots \\ c_n(z_0) c_n(z_1) ... c_n(z_{d-1}) \\ \vdots \\ c_{d-1}(z_0) c_{d-1}(z_1) ... c_{d-1}(z_{d-1}) \end{pmatrix} = \begin{pmatrix} \prod_{k=0}^{d-1} c_0(z_k) \\ \vdots \\ \prod_{k=0}^{d-1} c_n(z_k) \\ \vdots \\ \prod_{k=0}^{d-1} c_{d-1}(z_k) \end{pmatrix} \equiv \begin{pmatrix} Y_{01} \\ \vdots \\ Y_{n1} \\ \vdots \\ Y_{d-1,1} \end{pmatrix} \tag{7.18}$$

which is a matrix of dimensions $d \times 1$. Its complex conjugate is a matrix of dimensions $1 \times d$.

$$< \tilde{\mathcal{Z}} | = \left( \prod_{k=0}^{d-1} c_0(z_k) \quad \ldots \quad \prod_{k=0}^{d-1} c_n(z_k) \quad \ldots \quad \prod_{k=0}^{d-1} c_{d-1}(z_k) \right) \equiv \left( X_{10} \quad \ldots \quad X_{1n} \quad \ldots \quad X_{1d-1} \right) \tag{7.19}$$

Consequently its projector is a matrix $d \times d$ :

$$\begin{aligned} | \tilde{\mathcal{Z}} >< \tilde{\mathcal{Z}} | = \begin{pmatrix} Y_{01} \\ \vdots \\ Y_{n1} \\ \vdots \\ Y_{d-1,1} \end{pmatrix} \left( X_{10}, .., X_{1n}, ..., X_{1d-1} \right) = \begin{pmatrix} Y_{01} \cdot X_{10} & \ldots & \ldots & \ldots & Y_{01} \cdot X_{1,d-1} \\ \vdots & \ddots & \vdots & & \vdots \\ \vdots & & Y_{n1} \cdot X_{1n} & & \vdots \\ \vdots & \vdots & \vdots & \ddots & \vdots \\ Y_{d-1,1} \cdot X_{10} & \ldots & \ldots & \ldots & Y_{d-1,1} \cdot X_{1,d-1} \end{pmatrix} = \\ = \sum_{m,n=0}^{d-1} Y_{m1} \cdot X_{1n} \cdot \mathcal{u}_n \end{aligned} \tag{7.20}$$

An arbitrary element of the projector matrix is

$$\begin{aligned} \left( | \tilde{\mathcal{Z}} >< \tilde{\mathcal{Z}} | \right)_{mn} &= Y_{m1}(z_k) \cdot X_{1n}(z_k^*) = \prod_{k=0}^{d-1} c_m(z_k) c_n(z_k^*) = \\ &= \frac{1}{\left[ {}_p\tilde{F}_q\left(| z_k |^2\right) \right]^d} \frac{1}{\left[ \sqrt{{}_p\rho_q(m)} \right]^d} \frac{1}{\left[ \sqrt{{}_p\rho_q(n)} \right]^d} \prod_{k=0}^{d-1} (z_k)^m (z_k^*)^n \end{aligned} \tag{7.21}$$

A completeness relation must be valid also for these truncated coherent states $| \tilde{\mathcal{Z}} >$

$$\int d\mu\left(\tilde{\mathcal{Z}}\right) |\tilde{\mathcal{Z}}><\tilde{\mathcal{Z}}|=1 \tag{7.22}$$

If the variables $z_k$ are independent, we can write the following products

$$d\mu\left(\tilde{\mathcal{Z}}\right)=\prod_{k=0}^{d-1} d\mu(z_k)=\prod_{k=0}^{d-1}\frac{d\varphi_k}{2\pi}\, d\left(|z_k|^2\right)\tilde{h}_d\left(|z_k|^2\right) \tag{7.23}$$

where $\tilde{h}_d\left(|z_n|^2\right)$ is the weight function of the integration measure, for individual coherent state $|z_n>$. Then, we have

$$\prod_{k=0}^{d-1}\int_0^{2\pi}\frac{d\varphi_k}{2\pi}\int_0^{\infty} d\left(|z_k|^2\right)\tilde{h}_d\left(|z_k|^2\right)\sum_{m,n=0}^{d-1} Y_{m1}\cdot X_{1n}\cdot \mathcal{U}_n=1 \tag{7.24}$$

It follows that each integral must be equal to unity.

$$\sum_{m,n=0}^{d-1}\int_0^{\infty} d\left(|z_k|^2\right)\frac{\tilde{h}_d\left(|z_k|^2\right)}{\left[{}_p\mathcal{F}_q\left(|z_k|^2\right)\right]^d}\frac{1}{\left[\sqrt{{}_p\rho_q(m)}\right]^d}\frac{1}{\left[\sqrt{{}_p\rho_q(n)}\right]^d}\prod_{k=0}^{d-1}\int_0^{2\pi}\frac{d\varphi_k}{2\pi}(z_k)^m\left(z_k^*\right)^n=1 \tag{7.25}$$

We already know that the angular integral has the value $\left(|z_k|^2\right)^n\delta_{mn}$, so the relation above becomes:

$$\sum_{n=0}^{d-1}\prod_{k=0}^{d-1}\int_0^{\infty} d\left(|z_k|^2\right)\frac{\tilde{h}_d\left(|z_k|^2\right)}{\left[{}_p\mathcal{F}_q\left(|z_k|^2\right)\right]^d}\left(|z_k|^2\right)^n=\left[{}_p\rho_q(n)\right]^d=\left[\Gamma(\boldsymbol{a}/\boldsymbol{b})\right]^d\left[\Gamma(1+n)\frac{\prod_{j=1}^{q}\Gamma(b_j+n)}{\prod_{i=1}^{p}\Gamma(a_i+n)}\right]^d \tag{7.26}$$

where we took into account that the structure constants ${}_p\rho_q(n)$ are expressed through Euler gamma functions.

The solution is proportional with the Meijer G-function:

$$\begin{gathered}\tilde{h}_d\left(|z_k|^2\right)=\left[\Gamma(\boldsymbol{a}/\boldsymbol{b})\right]^d\left[{}_p\mathcal{F}_q\left(|z_k|^2\right)\right]^d\times\\ \times G_{pd,(q+1)d}^{(q+1)d,\,pd}\left(|z_n|^2\left|\begin{matrix}/ & ; & \{a_i-1\}_{i=1}^{p},...,\{a_i-1\}_{i=1}^{p}\\ 0,...,0,\,\{b_j-1\}_{j=1}^{q},...,\{b_j-1\}_{j=1}^{q} & ; & /\end{matrix}\right.\right)\end{gathered} \tag{7.27}$$

Finally, the integration measure for one independent variable is

$$\begin{gathered}d\mu(z_k)=\left[\Gamma(\boldsymbol{a}/\boldsymbol{b})\right]^d\frac{d\varphi_k}{2\pi}d\left(|z_k|^2\right)\left[{}_p\mathcal{F}_q\left(|z_k|^2\right)\right]^d\times\\ \times G_{pd,(q+1)d}^{(q+1)d,\,pd}\left(|z_n|^2\left|\begin{matrix}/ & ; & \{a_i-1\}_{i=1}^{p},...,\{a_i-1\}_{i=1}^{p}\\ 0,...,0,\,\{b_j-1\}_{j=1}^{q},...,\{b_j-1\}_{j=1}^{q} & ; & /\end{matrix}\right.\right)\end{gathered} \tag{7.28}$$

Due to interaction with the environment, the multi-qudit state is altered; consequently, it must be described using the density operator.

$$\rho=\int d\mu\left(\tilde{\mathcal{Z}}\right)P_d\left(|\tilde{\mathcal{Z}}|^2\right)|\tilde{\mathcal{Z}}><\tilde{\mathcal{Z}}| \quad , \quad P_d\left(|\tilde{\mathcal{Z}}|^2\right)=\prod_{n=0}^{d-1}P_d\left(|z_k|^2\right)\mathcal{U}_n \tag{7.29}$$

Therefore, the density operator in the representation of truncated generalized coherent states becomes

$$\hat{\rho} = \sum_{m,n=0}^{d-1} \rho_{mn} \cdot \mathcal{U}_n \equiv \sum_{m,n=0}^{d-1} \left[ \int_0^{2\pi} \frac{d\varphi_n}{2\pi} \int_0^{\infty} d\left(|z_n|^2\right) \tilde{h}_d\left(|z_n|^2\right) P_d\left(|z_n|^2\right) \left(|\tilde{\mathcal{Z}}><\tilde{\mathcal{Z}}|\right)_{mn} \right] \cdot \mathcal{U}_n \tag{7.30}$$

On the other hand, the density operator in the representation of Fock vectors is

$$\hat{\rho} = \frac{1}{Z(\beta)} \sum_{n=0}^{d-1} e^{-\beta E_n} |n><n| = \sum_{n=0}^{d-1} \frac{e^{-\beta E_n}}{Z(\beta)} \mathcal{U}_n = \sum_{n=0}^{d-1} \rho_{nn} \cdot \mathcal{U}_n \tag{7.31}$$

The two expressions for the density operator must be equal. This means that each element within the square brackets […] must be equal to the corresponding element in the matrix sum $\rho_{nn}$, that is, it must satisfy the integral given above.

$$\int_0^{2\pi} \frac{d\varphi_n}{2\pi} \int_0^{\infty} d\left(|z_n|^2\right) \frac{\tilde{h}_d\left(|z_n|^2\right) P_d\left(|z_n|^2\right)}{\left[{}_p\mathcal{F}_q\left(|z_k|^2\right)\right]^d} \frac{\left(z_k\right)^m}{\left[\sqrt{{}_p\rho_q(m)}\right]^d} \frac{\left(z_k^*\right)^n}{\left[\sqrt{{}_p\rho_q(n)}\right]^d} = \frac{e^{-\beta E_n}}{Z(\beta)} \delta_{mn} \tag{7.32}$$

The off-diagonal elements will be zero, which follows from solving the angular integral.

Using the following notation for the (for now) unknown function which depends on the temperature $T$ through the parameter $\beta$:

$$h_d^{(\beta)}\left(|z_n|^2\right) \equiv \frac{\tilde{h}_d\left(|z_n|^2\right) P_d\left(|z_n|^2\right)}{\left[{}_p\mathcal{F}_q\left(|z_k|^2\right)\right]^d} \tag{7.33}$$

we will have to solve the well-known integral associated with the Stieltjes moment problem

$$\int_0^{\infty} d\left(|z_n|^2\right) h_d^{(\beta)}\left(|z_n|^2\right) \left(|z_k|^2\right)^n = \frac{e^{-\beta E_n}}{Z(\beta)} \left[{}_p\rho_q(n)\right]^d \tag{7.34}$$

Written in this form, the integral cannot be solved without knowing the dependence of the energy eigenvalues $E_n$ on the principal quantum number $n$. In any case, the solution will be proportional to one of Meijer's G-functions.

The solution is simpler for the case of linear dependence $E_n = \hbar\omega(n + e_0)$. By omitting the zero term, we obtain $e(n) = n$, and having in mind that the structure constants ${}_p\rho_q(n)$ are expressed through Euler gamma functions

$${}_p\rho_q(n) \equiv \left[{}_pe_q(n)\right]! = \Gamma(\boldsymbol{\mathcal{a}}/\boldsymbol{\mathcal{b}})\, \Gamma(1+n) \frac{\prod_{j=1}^{q} \Gamma(b_j + n)}{\prod_{i=1}^{p} \Gamma(a_i + n)} \tag{7.35}$$

consequently, the integral becomes

$$\int_0^{\infty} d\left(|z_n|^2\right) \tilde{h}_d^{(\beta)}\left(|z_n|^2\right) \left(|z_k|^2\right)^n = \left(1 - e^{-\beta\hbar\omega}\right) \left[\Gamma(\boldsymbol{\mathcal{a}}/\boldsymbol{\mathcal{b}})\right]^d \left(e^{-\beta\hbar\omega}\right)^n \left[ \Gamma(1+n) \frac{\prod_{j=1}^{q} \Gamma(b_j + n)}{\prod_{i=1}^{p} \Gamma(a_i + n)} \right]^d \tag{7.36}$$

After the standard procedure, i.e. changing $n = s - 1$, the solution of this Stietjes moment problem is

$$h_d^{(\beta)}\left(|z_n|^2\right)=\frac{\tilde{h}_d\left(|z_n|^2\right)P_d\left(|z_n|^2\right)}{\left[{}_p\mathcal{F}_q\left(|z_k|^2\right)\right]^d}=\left(e^{\beta\hbar\omega}-1\right)\left[\Gamma\left(\boldsymbol{a}/\boldsymbol{b}\right)\right]^d\times$$

$$\times G_{pd,(q+1)d}^{(q+1)d,\,pd}\left(e^{\beta\hbar\omega}|z_n|^2\left|\begin{matrix}/ & ; & \{a_i-1\}_{i=1}^{p},...,\{a_i-1\}_{i=1}^{p}\\ 0,...,0,\{b_j-1\}_{j=1}^{q},...,\{b_j-1\}_{j=1}^{q} & ; & /\end{matrix}\right.\right) \tag{7.37}$$

From these relations, the expression for the quasi *P*-distribution for the individual variable $z_k$ is obtained:

$$P_d\left(|z_k|^2\right)=\left(e^{\beta\hbar\omega}-1\right)\frac{G_{pd,(q+1)d}^{(q+1)d,\,pd}\left(e^{\beta\hbar\omega}|z_k|^2\left|...\right.\right)}{G_{pd,(q+1)d}^{(q+1)d,\,pd}\left(|z_k|^2\left|...\right.\right)} \tag{7.38}$$

which has the same mathematical structure as for the case of the complex variable $\mathcal{Z}\equiv\sum_{k=0}^{d-1}z_k\,\mathcal{u}_k$.

Consequently, using the general formula, Eq. (1.15), we obtain the global *P*-quasi distribution expression $P_d\left(|\tilde{\mathcal{Z}}|^2\right)$:

$$P_d\left(|\tilde{\mathcal{Z}}|^2\right)=\left(e^{\beta\hbar\omega}-1\right)\frac{G_{pd,(q+1)d}^{(q+1)d,\,pd}\left(e^{\beta\hbar\omega}|\tilde{\mathcal{Z}}|^2\left|...\right.\right)}{G_{pd,(q+1)d}^{(q+1)d,\,pd}\left(|\tilde{\mathcal{Z}}|^2\left|...\right.\right)} \tag{7.39}$$

The Meijer *G*-function $G_{p,q}^{m,n}\left(z\left|\begin{matrix}\{a_i\}_{i=1}^{n}\,; & \{a_i\}_{i=n+1}^{p}\\ \{b_j\}_{j=1}^{m}\,; & \{b_j\}_{j=m+1}^{q}\end{matrix}\right.\right)$ does not have a general in the sense that it can be expressed in terms of elementary or special functions, but only for specific values of the order parameters $m,n,p,q$, as well as the upper and lower parameters $\{a_i\}_{i=1}^{p}$ and $\{b_j\}_{j=1}^{q}$.

For the harmonic oscillator, for which $p=q=0$, $\{a_i\}_{i=1}^{p}=\{b_j\}_{j=1}^{q}$ we obtain, using the Mellin-Barnes integral

$$G_{0,d}^{d,0}\left(e^{\beta\hbar\omega}|z_n|^2|\,0,\;\;...\;\;0\right)=\frac{1}{2\pi\,\mathrm{i}}\int\limits_{L}\left[\Gamma(s)\right]^d\left(e^{\beta\hbar\omega}|z_n|^2\right)^{-s}ds \tag{7.40}$$

In this case, this function is interpreted as the probability density of the product of $d$ independent, exponentially distributed random complex variables $z_0,...,z_{d-1}$.

For the particular case $d=2$ we will have

$$G_{0,2}^{2,0}\left(e^{\beta\hbar\omega}|z_k|^2|\,0,0\right)=2K_0\left(e^{\frac{1}{2}\beta\hbar\omega}|z_k|\right) \tag{7.41}$$

as well as

$$P_2\left(|z_k|^2\right)=\left(e^{\beta\hbar\omega}-1\right)\frac{K_0\left(e^{\frac{1}{2}\beta\hbar\omega}|z_k|\right)}{K_0\left(|z_k|\right)} \tag{7.42}$$

This result coincides with the one previously obtained for a system of pseudoharmonic oscillators examined within the framework of the representation of nonlinear coherent states $|z;k=1/2>$, where $k$ is the Bargmann index [25].

## 8. Concluding remarks

Based on the connection between coherent states and column matrices, in the paper we constructed and examined the properties of truncated generalized coherent states, labeled by $d$ independent complex variables $z_k$. The construction was carried out in two ways: 1.) as a linear combination of $d \times d$ dimensional projectors, with these $d$ complex variables serving as coefficients, $\mathcal{Z} = \sum_{k=0}^{d-1} z_k \, \mathcal{u}_k$; 2.) as a tensor product of truncated generalized coherent states, each depending on a single complex variable $z_k$, i.e. $|\tilde{\mathcal{Z}} >= \prod_{k=0}^{d-1} \otimes | z_k >$. We have shown that the truncated generalized coherent states, constructed in both ways, satisfy all the requirements imposed on coherent states; furthermore, they obey sub-Poissonian statistics, a fact demonstrated by calculating the generalized Mandel parameter. We have shown that the truncated generalized coherent states obtained via the first approach can be applied to the study of systems of independent, non-interacting bosons, while those obtained via the second can be useful in quantum computing. Due to the algebraic properties of these $d \times d$ singular diagonal matrices (in fact, Fock projectors), functions or operators that depend on a matrix argument decompose into independent components, each depending on a single complex variable. This is the fundamental property upon which the entire construction of truncated generalized coherent states is based. In tandem, we examined the properties of truncated generalized coherent states of the Barut-Girardello and Klauder-Perelomov types, both pure and mixed (thermal) states, the latter characterized by a density operator. From the properties examined, the conclusion emerges that the states of a multi-qubit system are truncated generalized coherent states. In practice, a multi-qubit system is affected during transmission due to interaction (thermal or magnetic) with the surrounding environment, leading to the phenomenon of decoherence, through which the information is initially partially lost, whereby pure states transform into mixed states. This situation is described by the density operator, the properties of which we examined above. Consequently, both ways of defining truncated generalized coherent states can be used as multi-qubits in quantum information.

In conclusion, we consider that truncated coherent states—constructed using a complex $d \times d$ diagonal matrix, which depends linearly on $d$ complex variables, as a labeling parameter—constitute an important contribution to expanding the current repertoire of coherent states, with applications in quantum optics and quantum information.